\PassOptionsToPackage{table}{xcolor}
\documentclass[letterpaper,twocolumn,10pt]{article}
\usepackage{usenix}

\usepackage{amssymb}
\usepackage{tikz}
\usetikzlibrary{shapes.geometric,arrows.meta,positioning,calc,fit,backgrounds}
\usepackage{amsmath}
\usepackage{array}
\usepackage{xurl}
\usepackage{tabularx}
\usepackage{booktabs}
\usepackage{subcaption}
\usepackage{xcolor}
\newcommand{\gradcell}[6]{
  \pgfmathparse{int(round(max(0,min(100,100*(#1-#2)/(#3-#2)))))}%
  \xdef\gcv{\pgfmathresult}\cellcolor{#5!\gcv!#4!#6}}
\newcommand{\gradcelltext}[7]{
  \pgfmathparse{int(round(max(0,min(100,100*(#1-#2)/(#3-#2)))))}%
  \xdef\gcv{\pgfmathresult}\cellcolor{#5!\gcv!#4!#6}#7}
\usepackage{algorithm}
\usepackage{algpseudocode}

\usepackage{enumitem}
\usepackage{soul}

\newcommand{\tnone}{None}
\newcommand{\tclick}{Self-attestation}
\newcommand{\taccount}{Account wall}
\newcommand{\tid}{Age verification}
\newcommand{\tgeo}{Geo-block}

\hypersetup{
    colorlinks=true,urlcolor=purple,linkcolor=cyan,citecolor=cyan
}

\setlist[itemize]{itemsep=0pt, topsep=2pt, parsep=0pt, partopsep=0pt, leftmargin=*}

\newcommand{\NStudyOneControl}{28,721}
\newcommand{\NStudyOneTreated}{4,696}
\newcommand{\NStudyTwoAgeGate}{500}
\newcommand{\NStudyTwoGeoBlock}{163}
\newcommand{\NStudyTwoMatchedCtrl}{3,658}
\newcommand{\PanelMachines}{107,444}
\newcommand{\PanelTenureMedian}{17}
\newcommand{\PanelVPNEver}{8.9}
\newcommand{\PanelWeeks}{210}
\newcommand{\SoneATTCompliant}{-0.313}

\newcommand{\SoneATTDifference}{0.444}

\newcommand{\SoneATTDifferencePct}{55.9}
\newcommand{\SoneATTMain}{-0.013}
\newcommand{\SoneATTMainP}{0.6911}
\newcommand{\SoneATTNoncompliant}{0.132}
\newcommand{\SoneATTNoncompliantP}{0.0086}

\newcommand{\SoneNStacks}{24}

\newcommand{\SonePlaceboATTPct}{-0.7}

\newcommand{\StwoAgegateCompliant}{0.135}
\newcommand{\StwoAgegateCompliantP}{0.1964}
\newcommand{\StwoAgegateDifference}{-0.104}
\newcommand{\StwoAgegateDifferenceP}{0.4383}
\newcommand{\StwoAgegateMain}{0.092}
\newcommand{\StwoAgegateMainP}{0.1037}
\newcommand{\StwoAgegateNoncompliant}{0.031}
\newcommand{\StwoAgegateNoncompliantP}{0.6894}

\newcommand{\StwoGeoblockCompliant}{-0.245}
\newcommand{\StwoGeoblockCompliantP}{0.0239}
\newcommand{\StwoGeoblockDifference}{0.534}
\newcommand{\StwoGeoblockDifferenceP}{0.0006}
\newcommand{\StwoGeoblockMain}{0.129}
\newcommand{\StwoGeoblockMainP}{0.1414}
\newcommand{\StwoGeoblockNoncompliant}{0.289}
\newcommand{\StwoGeoblockNoncompliantP}{0.0103}

\newcommand{\StwoGeominusageDifference}{0.637}
\newcommand{\StwoGeominusageDifferenceP}{0.0019}
\newcommand{\StwoGeominusageMain}{0.037}
\newcommand{\StwoGeominusageMainP}{0.7226}

\begin{document}

\date{}

\title{\Large \bf The Impact of US Age Verification Laws on Adult Content Consumption}

\author{
{\rm Alejandro Cuevas}\\
Princeton University
\and
{\rm Mohamed Moustafa Dawoud}\\
UC Santa Cruz
\and
{\rm Zhibin Shen}\\
Columbia University
\and
{\rm Ram Sundara Raman}\\
UC Santa Cruz
\and
{\rm Manoel Horta Ribeiro}\\
Princeton University
} %

\maketitle

\begin{abstract}

Age verification (AV) laws are gaining traction worldwide to reduce children’s exposure to potentially harmful content online.
However, critics argue that AV laws are either ineffective because they can be easily bypassed (e.g., with VPNs), or counterproductive because they may displace minors and adults alike from compliant to potentially less safe sites.
Evaluating these hypotheses is challenging, as websites respond to AV laws differently (if at all), and experiments may fail to capture the sensitive, private context in which users encounter age verification.
We address this challenge by combining a large panel of mobile browsing histories from 2022 to 2025 ($n$=107,444) with measurements of how 948 adult websites responded to AV laws across all 50 US states.
We conduct two complementary difference-in-differences studies: the first exploits the staggered enactment of AV laws to estimate their impact on compliant and non-compliant adult website visits and VPN use; the second estimates how users respond to age-verification gates and geolocation-based blocks.
We find that AV laws reduce time spent on compliant websites relative to non-compliant ones, but this substitution is driven more by geolocation-based blocks than by age-verification gates. When given the option to verify their age, many users do so rather than switch to a non-compliant website. Altogether, our findings suggest that the effects of AV laws depend critically on how websites comply and reveal a gap between users’ stated privacy concerns and revealed behavior.

\end{abstract}

\section{Introduction}

Restricting minors' access to pornography has long been a concern for Internet regulators~\cite{eucouncil1998protection,scoblionkov_net_1998}, reflecting longstanding social norms and concerns around the harms of exposure to sexually explicit material~\cite{keen2020exposing,krislov_ginzburg_1968}.
Recently, age verification (AV) laws emerged as a prominent regulatory response worldwide. A growing number of jurisdictions, including the UK~\cite{ofcom2025agechecks}, Brazil~\cite{brazil2025digitalchild}, Australia~\cite{esafety2026adultcontent}, the Philippines~\cite{philippines2022osaec}, and increasingly more US states~\cite{sec2025ageverification}, require users to verify their age to access pornographic websites.

While the goal of AV laws is to protect minors, verification requirements apply to \textit{all} users and may therefore reshape adult content consumption more broadly~\cite{sc-paxton}. These laws typically require users to provide identifying information (e.g., official IDs), which, in such a sensitive context, raises privacy concerns~\cite{liu2026adequately,lavermicocca2026x-rated}. Consequently, critics worry that users may avoid verification by using virtual private networks (VPNs) or by shifting their consumption from compliant websites to noncompliant alternatives~\cite{lang2026ageverification,brown2026online}. This displacement may be counterproductive, as noncompliant websites may have weaker content moderation practices and consequently provide fewer safeguards against harmful or illegal material, including depictions of sexual violence and non-consensual intimate imagery~\cite{houbron2022pornography}.

Prior work suggests that users are concerned about age verification and may seek to circumvent it. In a 1,635-participant experiment, only 18–27\% of users were willing to complete government-ID checks, compared with 51\% for facial age estimation~\cite{lin2026proveage}. Search trends similarly show increased interest in circumvention tools such as VPNs following the introduction of age-verification laws~\cite{lang2026ageverification}. Yet these studies do not directly observe how users respond to age verification---an important limitation given the well-documented gap between privacy preferences and observed behavior~\cite{acquisti2016economics}.

Investigating the effects of AV laws requires observing both adult websites' responses to the law and, in turn, users' behavioral responses to changes implemented by each website. Doing so ``in the wild'' presents two major challenges. First, obtaining browsing data is hard, particularly for sensitive behaviors like adult content consumption. Second, website compliance must be measured as it varies across websites and jurisdictions. The same website may implement {\emph{age verification}} in one jurisdiction, block access altogether in another (\emph{geo-blocking}), and refuse to comply elsewhere. Recent work has begun to address these challenges, but focuses on a limited set of websites~\cite{brown2026online} or jurisdictions~\cite{minocha2026papers}, and does not distinguish how behavioral responses vary across different compliance mechanisms. Consequently, we lack both a comprehensive assessment of compliance at scale and across jurisdictions, as well as an evaluation of users' behavioral change in response to AV laws---both of which are necessary to evaluate the possible unintended effects of these policies.

In this paper, we overcome these challenges by combining longitudinal mobile browsing histories from 2022 to 2025 with a comprehensive measurement of how 948 adult websites responded to AV laws across all 50 US states. We obtain the former from Comscore, which passively records consenting participants' mobile web and app activity. To construct the latter, we develop a measurement infrastructure that systematically accesses each of 948 adult websites from every US state, entailing nearly 50,000 website-state pairs, that allows us to map the current compliance landscape across adult sites. Furthermore, we combine mobile browsing data with our measurement pipeline to test three pre-registered hypotheses
\footnote{Pre-registration: \url{https://doi.org/10.17605/OSF.IO/M8WXN}}
about the effects of AV laws. Namely, that they (\textbf{H1}) do not significantly reduce adult content consumption on either the extensive (i.e., whether people engage) or intensive margin (i.e., the amount consumed by those who engage);
(\textbf{H2}) shift consumption from compliant to noncompliant websites; and
(\textbf{H3}) increase VPN use, particularly among users who previously consumed adult content.

We test these hypotheses using two complementary designs. Study~1 exploits the staggered adoption of age-verification laws across US states. Study~2, an exploratory mechanism analysis, compares devices encountering an age-verification gate or geographic block. Study 1 finds no statistically detectable change in total adult-content consumption or VPN use. It does, however, reveal substantial displacement: consumption of compliant websites falls by 26.8\%, while consumption of noncompliant websites rises by 14.1\%. Study 2 indicates that geographic blocks, rather than age-verification gates, drive this displacement. After an age-verification encounter, we find no statistically detectable change in browsing across website groups, and more than 60\% of qualifying encounters are followed by continued browsing on the same website. Geographic blocks instead redirect browsing toward noncompliant websites.

These findings indicate that, among adults, age-verification laws can leave total consumption unchanged while shifting observed browsing toward noncompliant websites---and that this effect depends on how websites respond. This has direct implications for policy design: websites that geo-block users generate substantial displacement toward noncompliant alternatives, whereas age-verification mechanisms that preserve access for adults after verification do not. Our geo-block findings may also inform concerns about minors, whom these laws are intended to protect. Adults can pass an age-verification gate, but minors cannot truthfully do so; for them, a gate may act more like a geo-block. Although we cannot determine whether minors respond similarly, our results demonstrate that blocking access to a site can induce substitution toward noncompliant websites under real-world conditions. More broadly, age-verification laws are only as effective as the way websites implement them: those choices shape how users respond, and how users respond determines what the law actually achieves.

\section{Background}
\label{sec:background}

\paragraph{US age verification laws.}
The current wave of US age verification (AV) laws began with Louisiana's Act 440, enacted in 2022 and effective January 1, 2023. The law created civil liability for covered commercial websites that failed to use a ``reasonable age verification method'' and prohibited retaining identifying information after access was granted~\cite{la-rs-9-2800-29}. We use ``age verification'' broadly to include both checks of a user's exact age (e.g., government ID verification) and \textit{age estimation} methods, such as facial scans (Appendix~\ref{apx:terminology}). By January 2026, 25 states had active laws regulating access to online pornography through age verification~\cite{liu2026adequately,minocha2026papers}. Most follow the same general design: they apply when a threshold share of a website consists of material defined as harmful to minors, require more than one-click \textit{self-attestation}, and permit government identification, digital identification, or other commercially reasonable methods. Coverage thresholds, accepted methods, privacy requirements, and enforcement provisions vary by state~\cite{liu2026adequately,minocha2026papers}. We refer the reader to Liu et al. for a more comprehensive overview~\cite{liu2026adequately}.
These laws regulate minors' access, but the friction introduced by verification requirements applies to every visitor. In \emph{Free Speech Coalition v. Paxton}, the Supreme Court upheld Texas's law, reasoning that age verification imposes an incidental burden on adults' access to protected speech while advancing the state's interest in shielding minors from sexual material~\cite{sc-paxton}. The decision held that the law was constitutional, but it did not address whether deployed systems are effective, privacy-preserving, or implemented consistently across websites~\cite{liu2026adequately, minocha2026papers}.

\paragraph{Website responses.}
Legal requirements stipulate but do not determine the barrier that a visitor encounters. Websites may introduce an age or identity check, place content behind an account or subscription wall, block access from the state, or remain open (not complying with the law). These choices vary across websites, creating an uneven landscape of compliance. Aylo, the parent company of Pornhub, has stated that leaving decisions of compliance in the hands of individual websites has allowed unregulated sites to fill the gaps of responsible operators, leading users to ``darker, unregulated corners of the Internet''~\cite{aylo2026announcement}. After AV laws took effect in the US, several of Aylo's sites opted to geo-block visitors from states with these laws, showing visitors a notice urging them to contact their representatives instead. In parallel, other sites implemented age verification mechanisms and many others simply remained open~\cite{agarwal2026ageverification}. A geo-block is fundamentally different from an age verification \textit{gate}: the former removes the requested website as an option, whereas the latter leaves a path to the content if the visitor completes the check. While both mechanisms are acceptable forms of compliance, differences in implementation choices likely affect users' behavioral responses. After facing an age gate, a visitor can complete verification, move to another website, use a VPN, or stop browsing. A geo-block removes verification entirely, requiring visitors to change their location (e.g., with a VPN) to visit the site. Blake warned that VPNs, Tor, and proxies let anyone, including minors, bypass verification~\cite{blake2019age}. However, we lack empirical evidence on whether different compliance mechanisms cause different behavioral responses across users.

\section{Related Work}
\label{sec:related-work}

\paragraph{Deployment, security, and privacy.}
Prior work establishes that deployed AV systems have low adoption and are often weak. Before AV laws took effect around the world, Vallina et al. found little to no adoption of age verification mechanisms across adult websites, with Pornhub in Russia being the notable exception~\cite{vallina2019tales}. More recently, following the passage of AV laws in the US, Minocha et al. crawled the CrUX top one million websites from Texas, Georgia, and New York, identified third-party AV providers, and analyzed the security and privacy properties of Yoti~\cite{minocha2026papers}. Their results show low adoption among self-identified adult websites and extensive collection and sharing of sensitive data. Lavermicocca et al. conduct a similar study in four European countries, but audit the websites manually to increase the precision and granularity of their measurements. They find weaknesses in document checks, biometric age estimation, and website integration under realistic attacks~\cite{lavermicocca2026x-rated}. Yao et al. similarly find that only 3.67\% of 31,750 adult-oriented Android applications implement any age check and that many deployed checks can be bypassed~\cite{yao2025easy}. Eltaher et al.\ find that six major social platforms rely on easily bypassed self-declared age checks, unlike stronger age assurance in finance and betting~\cite{eltaher2025digital}. These studies measure provider integration, technical properties, or vulnerabilities, and highlight differences in precision across measurement methods. We extend this work with an automated, high-precision pipeline that measures the compliance mechanism users actually encounter across all 50 US states.

\paragraph{Attitudes and verification behavior.}
Surveys and interviews find support for limiting minors' access alongside substantial concern about the privacy, security, and effectiveness of specific verification methods~\cite{wright2025attitudes,woodley2025australian, luria2025teenparent}. Such attitudes may not predict behavior in context: privacy preferences are uncertain, context-dependent, and sensitive to the immediate costs of a decision~\cite{acquisti2015privacy}. Lin et al. provide the closest behavioral evidence through a deceptive web experiment with 1,635 adults. Completion ranged from 99\% for one-click self-attestation and 86\% for email estimation to 51\% for facial estimation and 18--27\% for government-identification variants~\cite{lin2026proveage}. Their experiment isolates the effect of age verification methods in a controlled R-rated media setting. We instead observe naturally-occurring encounters with adult websites and measure browsing after those encounters.

\paragraph{Behavioral effects of AV laws.}
Several concurrent studies estimate how users adapt after US state laws take effect. Using state-level Google Trends and synthetic controls, Lang et al. find lower search interest for a prominent compliant website and higher interest in an unrestricted competitor and VPNs~\cite{lang2026ageverification}. Spencer reaches similar conclusions using state-level Google Trends data and a staggered difference-in-differences design, finding a shift in searches toward noncompliant sites and increased VPN search interest~\cite{spencer2025ageverification}. However, Google Trends measures normalized search interest rather than visits or consumption. Agarwal et al. analyze domain--state--week traffic for 24 major adult websites across 15 states. They find the largest losses at websites that block access or introduce verification, and gains of up to 35--40\% at large websites that remain open~\cite{agarwal2026ageverification}. Yet their aggregate traffic data do not identify individual browsing behavior or VPN use. A related content-moderation shock shows a similar pattern. After MindGeek (now Aylo) removed about 80\% of Pornhub's free library in December 2020, visits to its sites fell by 36--42\% within a month, while traffic shifted toward unmoderated fringe sites and search and aggregator intermediaries~\cite{madio2026asymmetric}.

Recent work has relied on passive measurements to study behavioral responses. In the UK, Ofcom passively measured the devices of 701 children aged 8--14 and found that some visited pornography sites without age checks, but the study was not designed to establish causal effects~\cite{ofcom2026ageassurance}.
Brown et al. provide the closest evidence to ours. Using a similar Comscore panel of approximately 550,000 desktop and mobile devices, they estimate a stacked difference-in-differences design centered primarily on Pornhub's shutdowns. Their preliminary results find that overall adult content consumption falls by roughly 10\%, with most prior consumption persisting through access to a few noncompliant websites, possible VPN circumvention, or substitution~\cite{brown2026online}. Similar to Agarwal et al. and Lang et al., their study focuses on a small set of websites (Pornhub, XVideos, and XNXX). Our work extends prior work in two ways. First in scale, we interactively measure the barriers presented by 948 websites in every US state. And second in depth, we quantify and test the effect on observed VPN usage and isolate the specific mechanisms that drive substitution.

\paragraph{Causal analysis of digital policies.}
Difference-in-differences designs are widely used to estimate the effects of policies and technologies. For settings with staggered adoption, Cengiz et al. introduced the stacked design that constructs separate treated and comparison cohorts around each adoption event which we apply in this study~\cite{cengiz2019effect}. Although this approach originated in applied economics, difference-in-differences designs have also been used to study computing-related interventions, including the arrival of broadband infrastructure~\cite{hjort2019arrival}, online privacy regulation~\cite{goldfarb2011privacy}, shutdowns after FOSTA/SESTA~\cite{zeng2022internet} and platform bans targeting online hate communities~\cite{chandrasekharan2017cantstay,hortaribeiro2023parler}.

\begin{figure*}
    \centering
    \includegraphics[width=\linewidth]{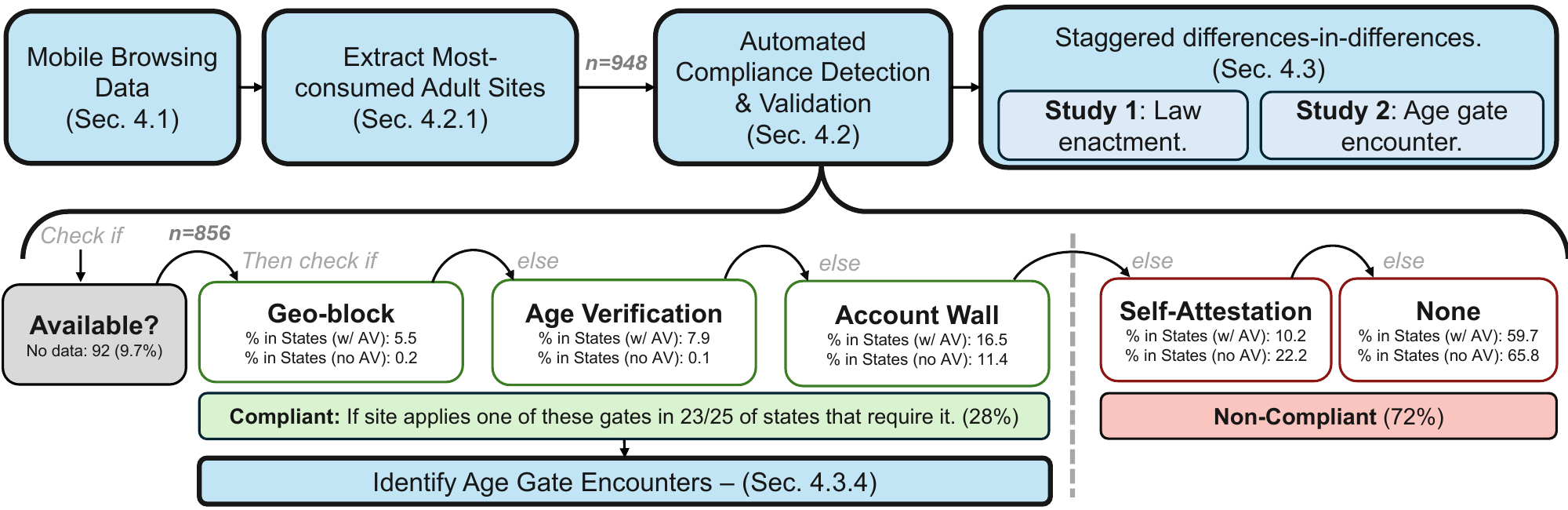}
    \caption{Overview of methodology with emphasis on the compliance labeling procedure and percentage breakdowns.}
    \label{fig:methods}
\end{figure*}

\section{Methods}
\label{sec:methodology}

Figure~\ref{fig:methods} summarizes our methodology.
We combine longitudinal mobile browsing histories from 2022–2025 (\S\ref{sec:mobile-data}) with measurements of adult websites' compliance with AV laws across all 50 US states (\S\ref{sec:compliance-methodology}). We analyze these data using a stacked difference-in-differences design (\S\ref{subsec:empirical-models}).

\subsection{Mobile Browsing Data}
\label{sec:mobile-data}

We use data from Comscore's mobile panel, a longitudinal panel of passively collected browsing and application activity from iOS and Android devices, often used in academic work~\cite{maarouf2025shortform,brown2026online}. Adult US participants provide informed consent to share their mobile usage data in exchange for monetary compensation, may optionally provide demographic and socioeconomic information, and can opt out at any point. We restrict our sample to participants with available geographic information.

The dataset includes timestamped website visits and app sessions for each device, including visits made during incognito browsing sessions. Visits made through VPNs are not recorded, but app-session timestamps allow us to observe when devices open VPN applications. We identify these apps using the list from Ramesh et al.\cite{ramesh2022vpnalz}, the ``TOPG VPN list''\cite{tvl}, and a manually verified set of applications identified by searching all app names for the \texttt{vpn} string. We obtain visits to adult domains through
Comscore's Client Focused Dictionary (CFD), a proprietary categorization system for websites and applications. We focus on websites categorized as ``XXX/Adult,'' which prior work has validated against an external blocklist~\cite{brown2026online} and which we also manually validate.

\begin{table}[t]
  \centering
  \small
  \begin{minipage}{\columnwidth}\centering
  \resizebox{\columnwidth}{!}{%
  \begin{tabular}{llrrrr}
  \toprule
  State & Effective & Devices & S1-Treat. & S2-Verif. & S2-Geo \\
  \midrule
  AL & 2024-10-01 & 2,137 & 147 & 14 & 5 \\
  AR & 2023-07-31 & 1,595 & 134 & 32 & 6 \\
  AZ & 2025-09-26 & 2,701 & 228 & 19 & 7 \\
  FL & 2025-01-01 & 5,380 & 329 & 23 & 11 \\
  GA & 2025-07-01 & 4,434 & 439 & 13 & 14 \\
  ID & 2024-07-01 & 489 & 43 & 5 & 1 \\
  IN & 2024-06-28 & 2,464 & 196 & 40 & 4 \\
  KS & 2024-07-01 & 825 & 47 & 14 & 1 \\
  KY & 2024-07-15 & 1,913 & 129 & 21 & 3 \\
  LA & 2023-01-01 & 2,675 & 211 & 31 & 2 \\
  MS & 2023-07-01 & 1,531 & 100 & 16 & 1 \\
  MO & 2025-11-30 & 3,777 & -- & -- & -- \\
  MT & 2024-01-01 & 267 & 36 & 4 & 0 \\
  NC & 2024-01-01 & 4,349 & 335 & 75 & 22 \\
  ND & 2025-08-01 & 356 & 30 & 0 & 2 \\
  NE & 2024-07-18 & 537 & 54 & 3 & 1 \\
  OH & 2025-09-30 & 5,314 & 479 & 5 & 9 \\
  OK & 2024-11-01 & 1,995 & 177 & 38 & 13 \\
  SC & 2025-01-01 & 1,457 & 124 & 16 & 2 \\
  SD & 2025-07-01 & 348 & 31 & 3 & 0 \\
  TN & 2025-01-14 & 3,777 & 396 & 32 & 15 \\
  TX & 2024-03-14 & 6,778 & 773 & 72 & 40 \\
  UT & 2023-05-03 & 1,026 & 99 & 12 & 2 \\
  VA & 2023-07-01 & 923 & 151 & 10 & 2 \\
  WY & 2025-07-01 & 121 & 8 & 2 & 0 \\
  Total &  & 57,169 & 4,696 & 500 & 163 \\
  \bottomrule
  \end{tabular}%
  }
  \end{minipage}
  \begin{minipage}{\columnwidth}
    \vspace{2pt}
    \raggedright
    \footnotesize
    \textit{Note:} Dashes indicate that Missouri is not included in the
    studies because its late law enactment leaves few time periods for estimation. Treatment dates generally coincide with statutory effective dates. For Indiana, Tennessee, and Texas, litigation temporarily enjoined enforcement; we therefore use the date on which the resulting access restriction was first observed rather than the statute's nominal effective date. These dates capture the intervention experienced by users and are thus the relevant dates for estimation.
  \end{minipage}
  \begin{minipage}{\columnwidth}\vspace{2pt}
    \caption{States with AV requirements and their effective dates, as well as the number of devices per study arm. }
  \label{tab:states}
  \end{minipage}
\end{table}

We link participants to US states using Comscore Markets, which are similar to Nielsen's~\cite{m-comscore-markets,brown2026online}. These markets are more granular than state-level designations and may cover two cities across state lines (e.g., Mobile-Pensacola, AL-FL). We exclude these devices when at least one state may have an AV law, as we cannot separate devices that may be in a control or treated state. For cross-state users in states that never have an AV law, we simply designate the label based on the state with the larger population. We also exclude the Washington, DC area. These criteria excluded 6\% of all devices.
Lastly, NJ, VT, NH, and DE are not visible in the final sample since their Comscore Market designation places them in larger neighboring states.

Our data allow us to construct a device-week-website panel of adult content consumption (in seconds). We winsorize time spent on each site at the 95th percentile before weekly aggregation. Using the compliance labels (\S\ref{sec:compliance-methodology}) we further distinguish consumption of compliant and non-compliant websites. For each device-week, we also compute VPN app activations and non-adult activity, which we use to determine whether the device had activity in a given week.

\subsection{Automating Compliance Detection}
\label{sec:compliance-methodology}

To relate AV laws to browsing outcomes, we first need to determine which access restrictions each site presents in each state. The same website may remain open in one state, require age verification in another, and geo-block users elsewhere, making manual measurement across websites and all 50 states impractical. We therefore select the most-consumed adult websites in our browsing data (\S\ref{sec:corpus}) and develop a crawler that visits each website from all 50 states using residential proxies (\S\ref{sec:crawler}). We classify the access restrictions encountered in each (website, state) pair using a five-category taxonomy (\S\ref{sec:taxonomy}) and an interaction-based rule classifier (\S\ref{sec:classifier}), which we validate against hand-labeled data (\S\ref{sec:validation}). Finally, we collect URL patterns associated with age-verification and geo-block encounters, allowing us to identify when users encounter these mechanisms in their browsing histories (\S\ref{subsec:matching}).

\subsubsection{Website Selection}
\label{sec:corpus}
We select the top 1,000 websites labeled as ``XXX/Adult'' by our data provider~\footnote{Comscore categorizes each website based on the majority content of that site. Websites are constantly re-evaluated for potential recategorizations.}, sorted by total watch time between 2022 and 2025. We then visit each site from a state without an AV law and check whether each site meets our inclusion criteria. To be included, the site must display or host pornographic media. There is debate on the precise definition of pornography across legal texts and scientific work~\cite{way2026landscape}. Here, we take a standard definition of pornography: `` the depiction of erotic behavior (as in pictures, movies, or writing) intended to cause sexual excitement''~\cite{m-p}. From the 1,000 websites, we excluded sites we could not reach, dating sites, and ad delivery networks. We also consolidated redirects and mirrors. This procedure yielded 948 candidate sites. These sites make up 95.3\% of adult content consumption in our sample.

\subsubsection{Crawler and Vantage Points}
\label{sec:crawler}

We measure the access restriction a visitor encounters by designing an interactive crawler. A recent line of work conducted a large scale analysis of AV providers by identifying the signatures in a rendered DOM~\cite{minocha2026papers}. On the other hand, another line of work measured compliance by manually browsing adult sites~\cite{lavermicocca2026x-rated}. The former trades precision for scale, while the latter achieves precision through manual analysis. We design a crawler that seeks to reconcile precision and automation by allowing it to interact with website elements.

We argue that interaction is necessary for three reasons.
First, provider code may be present without actively gating content; for example, because the integration is inactive or triggered only later in a browsing flow. As Minocha et al. state: bare domain-presence testing is ``a blunt tool [that] results in too many false-positives''~\cite{minocha2026papers}.
Second, some restrictions become apparent only after interaction. A generic self-attestation gate (``I am 18---Enter'') may lead to open content, an account wall, or an age verification check. Indeed, we find that around a third of the gates we classify require interaction to determine the resulting restriction.
Third, a site can serve the same client code to every state while activating gates only where a law requires. In our study, we find several sites that show different forms of compliance across states and also no age verification mechanisms even though an AV provider signature is present.

Our crawler uses Chromium via Playwright, allowing JavaScript gates and provider SDKs to execute. The exact browser, versions, and settings are in
Appendix~\ref{app:config}. Each visit uses a fresh browser context and mimics a first-time, unauthenticated visitor; we do not carry cookies, cache, or other browser state across visits. After loading and interacting with the page, we save its HTML and a screenshot and run the classifier described in \S\ref{sec:classifier}.

We query each site from all 50 states through residential proxies. While we attempt to use datacenter proxies, residential proxies more reliably geolocate to the intended state, as we quantify in Appendix~\ref{apx:datacenter-test} and as observed in prior measurement work~\cite{jueckstock2021towards,mcdonald2018403}.
Because these exit IPs belong to real devices, we discuss the ethics of residential proxying in the Ethical Considerations appendix. For each (state, site) query we set the browser timezone and locale to the state, grant geolocation permissions, and confirm through an \texttt{ipinfo.io} lookup that the exit IP geolocates to the intended state~\cite{minocha2026papers,singh2026roadsleadromevpn}.

\subsubsection{Compliance Mechanisms}
\label{sec:taxonomy}

We observed several ways in which websites control access. Some ask visitors to self-attest that they are adults. Others require an account or subscription before showing explicit content. And others initially show a ``safe-for-work'' (SFW) version of the site and reveal an age check only after the visitor clicks a thumbnail or player.

Based on these observations, we classify the outcome a visitor encounters into five categories.
\begin{itemize}
\item \textbf{\tgeo{}} when content is unavailable based on the visitor's location, indicated by geo-restriction text or a redirect to a known withdrawal page, such as a ``not available in [State]'' message;
\item \textbf{\tid{}} when accessing content requires an age or identity check--- regardless of the specific method employed. Some observed examples include facial estimation, government-ID checks, credit-card-based checks, and other age assurance gates provided by several third-party services. We do not separate verification from estimation, because we cannot observe which one a visitor used;
\item \textbf{\taccount{}} when accessing content requires login, registration, or subscription\footnote{We note that we cannot verify whether age assurance is conducted after account creation, yet we opt to treat these websites as compliant. We discuss the possible impact of this decision in \S\ref{sec:limitations}.};
\item \textbf{\tclick{}} when a one-click self-attestation, such as an ``I am 18'' popup, is sufficient to access content; and
\item \textbf{\tnone{}} when content is accessible without  these restrictions.
\end{itemize}

\subsubsection{Classifying Compliance Mechanisms}
\label{sec:classifier}

If every compliance mechanism had a unique marker and appeared when the page loaded, we could classify pages by searching their HTML. However, websites implement the same mechanism in different ways, and many gates appear only after a visitor clicks content. The reverse problem also occurs: a page may load verification code or show a login link without actually blocking access. We therefore classify what a visitor must do to reach content, rather than which scripts or words appear on the page. Following, we provide a high-level overview of our measurement pipeline. A more in-depth exposition of the code is available alongside the repository, discussed in the Open Science appendix.

The main issue which inhibits a direct analysis of a landing page is that gates do not appear immediately. For example, some pages first blur content or show a self-attestation prompt. Our crawler therefore performs one fixed round of interaction (Algorithm~\ref{alg:classify}). It may dismiss an ``Enter'' or ``I am 18'' prompt and click a content item to reveal the next gate. It returns if a click leaves the page. It never creates an account, pays, submits personal information, solves a CAPTCHA, or uploads an identity document.

The classifier then checks whether content is accessible. If websites shared a single content format, we could check for one standard element. However, websites use different video players, thumbnails, and page layouts. We therefore apply several checks in order. First, we count visible links that match our video and thumbnail selectors. We also look for visible players or content tiles, then for links inside the main page region between the header and footer, and finally at the total number of visible links. By combining the results of these signals, we determine whether content is available or not.  The selector sets and remaining thresholds are listed in Appendix~\ref{app:patterns} and Algorithm~\ref{alg:classify}.

A detected signal determines the label only when it corresponds to an active restriction. For example, geo-blocking text is ignored when content links remain accessible. An age-verification gate counts when it replaces the page with a blocking screen. A hidden script, background request, or filter that allows content to be accessed does not count as a gate. When several active restrictions appear, we assign one label by choosing the most stringent method detected, as shown in Figure~\ref{fig:methods}.  We apply this procedure separately to each website--state pair.

\subsubsection{Compliance Label Validation}
\label{sec:validation}
We validate our classifier against a hand-labeled random sample of $100$ websites drawn from the $948$-site corpus. Specifically, for each of the $100\times50 = 5{,}000$  (site, state) pairs, we assign a label using the post-interaction HTML, screenshots taken by the tool, and by visiting the sites directly through the same state's proxy. Of the $100$ sites, $13$ were unreachable or raised errors and thus excluded, leaving $87$ sites ($87\times50 = 4{,}350$ pairs). For $2$ of these sites ($100$ pairs), our captures were too incomplete to label, and we count them as errors. Across the $4{,}350$ pairs, the automated labels matched the manual labels on $93.8\%$ of cases ($4{,}081/4{,}350$).
We also collapse the five labels to a binary judgment of whether a site presents any detected signal (i.e., \textit{\tclick{}}, \textit{\taccount{}}, \textit{\tid{}}, \textit{\tgeo{}}). On this split the classifier reaches a precision of ${99.0\%}$ and a recall of ${93.5\%}$ ($\mathit{TP}=1{,}434$, $\mathit{FP}=15$, $\mathit{FN}=100$,
$\mathit{TN}=2{,}701$). This split measures whether the classifier detects any signal, and is distinct from the compliant and non-compliant split of \S\ref{sec:compliance}.

Errors are asymmetric: we observe $100$ false negatives but only $15$ false positives.
All false positives occur on a single site, where the classifier interprets a one-click popup as a gate on otherwise open pages. False negatives primarily occur when a popup obscures a stronger gate, causing the classifier to label the page as \tnone{}. Thus, our classifier tends to under-detect rather than over-detect a barrier, including gates that surface only past our single-round interaction. Appendix~\ref{app:confusion} reports the full confusion matrix.

\paragraph{From state-level labels to website compliance.}
For a site to be fully \textit{compliant}, we expect it to present visitors with a compliant mechanism in all states that require it. Most AV laws require covered websites to verify a visitor's age with government or digital identification or another commercially reasonable method and they do not accept one-click self-attestation (\S\ref{sec:background})~\cite{la-rs-9-2800-29,liu2026adequately}. Based on existing US laws, \textit{\tid{}} and \textit{\tgeo{}} are compliant responses, while \textit{\tclick{}} or the lack of any barrier would be considered non-compliant. The fact that some sites require registration before access to any content poses a measurement challenge. Because we do not register accounts we cannot verify whether age verification occurs after account registration. Given that account registration is traditionally associated with sites that require subscriptions as well as compliant sites like Pornhub, we allow \textit{\taccount{}} to be counted as a compliant response. Nonetheless, changing this label does not change our results.

In our manual validation, the classifier missed 7.6\% of compliant pairs, typically because a popup obscured a stronger gate. A website that complies in all 25 AV-law states could therefore appear non-compliant in about two of them. To accommodate this measurement error, we classify a website as compliant if it presents a compliant mechanism in at least one, and in all but at most two, of the states with active AV laws where we could observe its outcome (for most websites, at least 23 of 25). Our results also stay consistent when reducing the allowable number of misclassifications Appendix~\ref{apx:compliance-definitions}). These labels describe observed behavior and do not constitute legal determinations (see Ethical Considerations).

\subsection{Empirical Models}
\label{subsec:empirical-models}

Our two studies examine the effects of age verification (AV) at different levels. Study 1 exploits the fact that some states implemented age verification laws while others did not, a standard setup for policy evaluation~\cite{callaway2021difference}. This captures the overall effect of the regulatory regime, including how users and websites respond to the new legislation.  In contrast, Study 2 exploits variation in when users first encounter a website’s compliance response, allowing us to estimate how their behavior changes after encountering either an age-verification gate or a geolocation-based block.

In both studies, we use a stacked difference-in-differences (DiD) approach with a Poisson pseudo-maximum-likelihood (PPML) estimator. Together, the studies let us distinguish the overall effect of AV laws from behavioral responses to the specific compliance mechanisms through which users experience them.

\subsubsection{Model Specification}

We first describe the model for the simplified case in which all treated units receive treatment at the same time, then extend it to accommodate staggered treatments in \S\ref{subsubsec:stacked-did}.

We estimate the following event-study difference-in-differences specification using PPML. We use PPML rather than a linear model because our outcomes (e.g., time spent on adult websites) are non-negative, highly right-skewed, and contain many zeros. PPML models the conditional mean directly, naturally accommodating zero-valued observations, and providing consistent coefficient estimates in the presence of heteroskedasticity~\cite{silva2006log}. We use cluster-robust standard errors for inference.

The resulting specification is
\begin{equation}
\small
\mathbb{E}[Y_{it}\mid X]
=
\exp\left(
\sum_{\substack{e \in \mathcal{T} \\ e \neq r}}
\beta_e
D_i\mathbb{I}[t-T=e]
+\alpha_i+\gamma_t
\right),
\end{equation}
where $i$ indexes devices and $t$ indexes calendar time. $T$ denotes the treatment period, and $e=t-T$ denotes event time relative to treatment, such that $e=0$ is the treatment period. $D_i$ indicates whether device $i$ belongs to the treated group, while $\alpha_i$ and $\gamma_t$ are device and calendar-time fixed effects. We estimate a separate coefficient $\beta_e$ for each event time $e\in\mathcal{T}$ except the reference period $r$.%
\footnote{Suppose we observe five calendar periods, $t\in\{10,11,12,13,14\}$, with treatment occurring at $T=12$. These correspond to event times $e\in\{-2,-1,0,1,2\}$. If $r=-1$, we estimate four coefficients: $\beta_{-2}$, $\beta_0$, $\beta_1$, and $\beta_2$. The coefficient $\beta_2$ captures the relative change in the treated group's outcome two periods after treatment, compared with the contemporaneous change in the control group and relative to event time $-1$. As the model uses a log link, $\exp(\beta_2)=0.9$ corresponds to a 10\% relative decrease.}

The post-treatment coefficients can be interpreted as causal treatment effects under the parallel-trends assumption on a multiplicative scale, i.e., that absent treatment, the ratio of expected outcomes between treated and control devices would have remained constant over time. While this assumption cannot be directly tested, the pre-treatment coefficients let us assess its plausibility by examining whether the groups were already evolving differently before treatment. To distinguish changes in consumption of compliant and noncompliant websites, we extend this specification by jointly estimating separate coefficients for the two types of websites. We split each device observation into two, measuring consumption of compliant ($c=C$) and noncompliant ($c=N$) websites and estimate:

\begin{equation}
\label{eq2}
\small
\mathbb{E}[Y_{itc}\mid X]
=
\exp\left(
\begin{aligned}
&\sum_{\substack{e \in \mathcal{T} \\ e \neq r}}
    \beta^{C}_e D_i \mathbb{I}[t-T=e]\mathbb{I}[c=\mathrm{C}] \\
&+\sum_{\substack{e \in \mathcal{T} \\ e \neq r}}
    \beta^{N}_e D_i \mathbb{I}[t-T=e]\mathbb{I}[c=\mathrm{N}] \\
&+\alpha_{ic}+\gamma_{tc}
\end{aligned}
\right),
\end{equation}
where $c$ is the compliance status of websites. This specification allows us to directly test for a compliance-displacement effect by taking the difference $\Delta_e = \beta_e^N-\beta_e^C$. A positive $\Delta_e$ indicates that consumption shifted toward noncompliant websites relative to compliant websites following treatment.

\subsubsection{Stacked Difference-in-Differences}
\label{subsubsec:stacked-did}

The specifications above assume that treated units receive the treatment simultaneously. Yet, states enact age-verification laws on different dates in Study 1, and users first encounter compliance mechanisms on different dates in Study 2. This matters because recent literature has found that traditional difference-in-differences estimators can be biased under such ``staggered treatments''~\cite{goodman2021difference}. We therefore use a stacked difference-in-differences design~\cite{cengiz2019effect,wing2024stacked}.

The intuition behind stacking is that, for each treatment date, we construct a cohort (or ``stack'') containing the units treated on that date and a set of eligible control units that are never treated, or treated sufficiently late such that they remain untreated throughout the cohort's event window. We then combine these cohorts into a single ``stacked'' panel.

Formally, let $a$ index these cohorts. Stacking extends our original specification by allowing each device and time fixed effect to vary across cohorts:

\begin{equation}
\label{eq3}
\small
\mathbb{E}[Y_{iat}\mid X]
=
\exp\left(
\sum_{\substack{e\in\mathcal T\\e\neq r}}
\beta_e D_{ia}\mathbb I[t-T_a=e]
+\alpha_{ia}+\gamma_{at}
\right),
\end{equation}
where $D_{ia}$ indicates whether device $i$ is treated in cohort $a$, $T_a$ denotes the treatment date associated with cohort $a$, and $\alpha_{ia}$ and $\gamma_{at}$ are cohort-by-device and cohort-by-time fixed effects. The interpretation of $\beta_e$ remains similar to the simplified specification above: each coefficient captures the treatment effect at event time $e$ relative to the reference period $r$, now aggregated across treatment cohorts. We adapt Eq.~\ref{eq2} similarly by interacting the corresponding fixed effects with cohort $a$.

In Study~1, the event window spans 16 weeks before to 8 weeks after each law's effective date. We include devices observed at least once before and once after the law took effect within this window, and that had some adult browsing beforehand. For VPN use, we also report results without the adult-browsing requirement.

\subsubsection{VPN Usage}

We modify our main specification when studying VPN usage (Study 1) because VPN activations are rare: only \PanelVPNEver\% of devices ever activate a VPN, and fewer than 1\% do so around the passage of an AV law (Figure~\ref{fig:trajectories}). Rather than estimate week-specific event-study coefficients, we therefore collapse the event window into a single pre/post comparison.
We also replace the stack$\times$device fixed effects in our main specification with stack$\times$treated-group fixed effects, while retaining stack$\times$period fixed effects. Device fixed effects would identify the effect from the small subset of devices with within-device variation in VPN activation. The modified specification allows us to estimate whether AV laws increase both the probability that a device activates a VPN and the number of VPN activations, for all devices and also devices with any adult consumption.

\subsubsection{Compliance Encounters and Matching}
\label{subsec:matching}

In Study 2, each device's treatment time is its first observed encounter with either an age-verification gate or a geo-block. We identify these encounters from URLs observed in the browsing data. Age-verification flows often redirect users to a verification provider (e.g., \texttt{subdomain.yoti.com}), while geo-blocks often redirect users to a dedicated withdrawal page (e.g., \texttt{<site>.com/blocked-us-<state>}). Because these URLs are site-specific and not known in advance, we manually visit each compliant website, interact with its access restrictions, and record URLs that uniquely identify age-verification and geo-block encounters.

Unlike law enactment in Study 1, however, encountering a compliance mechanism is endogenous to browsing behavior: devices are more likely to encounter a gate or block during periods of greater adult content consumption. We therefore match each treated device to control devices with similar pre-encounter browsing trajectories before applying the stacked DiD design. We restrict the analysis to devices observed throughout the event window, $e\in[-6,+3]$, yielding a balanced panel.

For each treated device, we construct a 12-dimensional vector containing
$\log(1+\text{adult content consumption})$ and
$\log(1+\text{total device activity})$ for each of the six pre-encounter weeks, $e\in\{-6,\ldots,-1\}$. We exclude the encounter week because behavior during that week is mechanically related to the occurrence of an encounter. We match treated devices to qualifying controls using Mahalanobis distance,
\[
d(x_t,x_c)
=
\frac{1}{\sqrt{K}}
\sqrt{(x_t-x_c)^\prime\Sigma^{-1}(x_t-x_c)},
\]
where $K=12$ and $\Sigma$ is estimated from overlapping pre-period windows drawn from the never-treated control pool. We select the number of nearest neighbors and distance caliper empirically. Figure~\ref{fig:s2_love_plot} reports covariate balance on the matched dimensions, pre-period VPN activity, and demographic characteristics not used for matching.

We then apply the stacked DiD specification from \S\ref{subsubsec:stacked-did} separately to age-verification and geo-block encounters, using $e=-1$ as the reference period. Because encounters are mechanically more likely during weeks of greater adult content consumption, we report the coefficient at $e=0$ but exclude it when summarizing post-encounter effects. Standard errors are clustered at the device level to account for control devices appearing in multiple matched stacks.

\section{Results}
\label{sec:results}

We first characterize how adult websites respond to AV laws across states. We then examine their effects on adult-content consumption, displacement toward noncompliant websites, and VPN use, including how these effects depend on the compliance mechanism. Finally, we conduct robustness checks.

\subsection{Panel Description}
\label{sec:data-summary}

\begin{figure}[t]
    \centering
    \includegraphics[width=\linewidth]{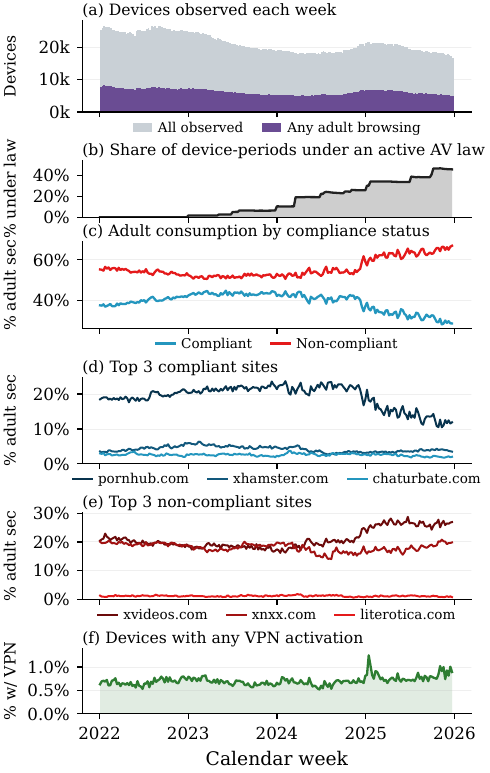}
    \caption{Descriptive breakdown of adult content consumption over the studied panel of participants.}
    \label{fig:adult-breakdown}
\end{figure}

The panel contains \PanelMachines{} devices observed over \PanelWeeks{} weeks from January 2022 through December 2025 (Table~\ref{tab:descriptives}). The median longest consecutive tenure is \PanelTenureMedian{} weeks. Panelists average 41.8 years of age (SD 14.7); 47.4\% are male, 52.6\% female, 42.0\% report children in the household, and 82.3\% use Android devices.
Devices average 1,021 minutes of mobile browsing and 11 minutes of adult browsing per observed week. Adult browsing is highly concentrated: 31,987 devices (29.8\%) record none, while light, moderate, and heavy users average 0.36, 4.49, and 43.22 minutes per week, respectively (Table~\ref{tab:intensity}). About 30\% of weekly device observations include adult browsing (Figure~\ref{fig:adult-breakdown}\textcolor{cyan}{a}).

Of all devices, 49.7\% reside in one of the 24 AV law states in Table~\ref{tab:states}, whose effective dates span January 2023 to September 2025; 3.5\% reside in Missouri, whose late-2025 law is excluded from Study~1; and 46.8\% reside in states without an AV law. Figure~\ref{fig:adult-breakdown}\textcolor{cyan}b shows the share of device observations under an AV law over time.

Non-compliant sites receive a higher share of adult content consumption and since 2024 the gap has been increasing, as shown in Figure~\ref{fig:adult-breakdown}\textcolor{cyan}{c}. This widening gap seems to correspond to a decrease in consumption in Pornhub (compliant) and an increase in XVideos and XNXX (non-compliant)---the top sites by consumption (Figures~\ref{fig:adult-breakdown}\textcolor{cyan}{d} and ~\ref{fig:adult-breakdown}\textcolor{cyan}{e}). Lastly, VPN use is uncommon: 8.9\% of devices ever open a VPN app, and about 0.7\% do so in an average week (Figure~\ref{fig:adult-breakdown}\textcolor{cyan}{f}).

Study~1 includes \NStudyOneTreated{} treated and \NStudyOneControl{} distinct control devices across \SoneNStacks{} law-date stacks. These devices have longer median tenures than the full panel (64 weeks for treated devices and 36 for controls, versus \PanelTenureMedian{} weeks), reflecting the sample's pre/post observation and prior-consumption requirements. Study~2 includes \NStudyTwoAgeGate{} age-gate and \NStudyTwoGeoBlock{} geo-block devices, matched to \NStudyTwoMatchedCtrl{} distinct controls as described in \S\ref{subsec:matching}. Geo-block devices average more adult browsing than age-gate devices (40 versus 28 minutes per week; 3.3\% versus 2.2\% of total browsing) and are more often male (63.2\% versus 59.0\%, compared with 47.4\% in the full panel), consistent with the study's encounter-based selection.

\begin{figure*}[t]
    \centering
    \includegraphics[width=\linewidth]{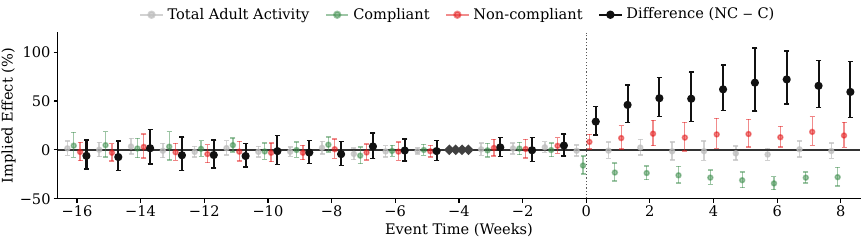}
    \caption{Effect of AV-law enactment on consumption at compliant and
    noncompliant sites (Study~1). Enactment reduces compliant-site
    consumption while increasing noncompliant-site consumption. The reference
    period is $e=-4$;
    }
    \label{fig:s1-compliance-interaction}
\end{figure*}

\subsection{How Websites Respond to AV Laws}
\label{sec:compliance}

\paragraph{AV laws induce change, albeit not sufficiently.}
Of the 948 websites in our sample, 856 (90.3\%) loaded in at least one state with an active AV law. The 92 websites that we could not access accounted for only 0.77\% of adult browsing time in the panel. Among the 856 classifiable websites, 242 (28\%) were compliant under the definition in \S\ref{sec:validation}, accounting for 41.34\% of adult-content consumption. Of these compliant websites, 139 (57\%) relied on an account or subscription wall, 58 (24\%) used age or identity verification, and 45 (19\%) geo-blocked visitors. These restrictions were generally targeted: 131 compliant websites (54.1\%) presented no compliant mechanism in states without an AV law. By contrast, the 614 non-compliant websites accounted for 58.66\% of adult-content consumption. In most states with AV laws, 87 (14.2\%) showed self-attestation gates, 514 (83.7\%) imposed no barrier, and 13 (2.1\%) presented a compliant mechanism, though in too few to meet our definition. Age verification appeared in 7.9\% of observations in states with an enforced law, compared with 0.1\% in states without one, while geo-blocking appeared in 5.5\% and 0.2\%, respectively. Conversely, one-click self-attestation was more common in states without an AV law (22.2\%) than in states with one (10.2\%). Thus, AV laws induce some websites to replace weak mechanisms with more stringent ones, although fewer than one-third of the websites in our sample comply.

\paragraph{Compliance is heterogeneous across websites and states.}
Websites vary both in whether they comply and in the mechanisms they deploy across states. State-level compliance rates ranged from 26.4\% in Ohio (222 of 841 accessible websites) to 31.9\% in Kansas (267 of 838). This means that 45 more websites presented a compliant mechanism in Kansas than in Ohio. Moreover, 66 websites presented a compliant mechanism in some states with AV laws, but in too few to meet our definition of compliance. The choice of mechanism also varied geographically in meaningful ways. In Louisiana, 77 of 846 websites (9.1\%) used age verification, compared with 35 (4.1\%) that geo-blocked visitors. In Alabama, the pattern was reversed: 67 of 840 websites (8.0\%) used geo-blocking, while 60 (7.1\%) used age verification. We identified 38 websites that used more than one compliance mechanism across states with AV laws. We also found that 119 websites imposed barriers in states without AV laws---including 21 that used age verification or geo-blocking, indicating that the effects of these laws can spill over beyond the jurisdictions in which they are active. Table~\ref{tab:per-state} reports the full state-level breakdown.

\begin{table}[tb]
  \centering
  \begin{minipage}{\columnwidth}\centering
  \resizebox{0.99\columnwidth}{!}{%
  \small
  \begin{tabular}{lrrrr}
  \toprule
   & Study 1 & \multicolumn{3}{c}{Study 2} \\
  \cmidrule(lr){2-2} \cmidrule(lr){3-5}
   & Enactment & Age verif. & Geo-block & Gap \\
  \midrule
  Total Adult & -0.013 & 0.092 & 0.129 & 0.037 \\
  \quad SE & (0.033) & (0.056) & (0.087) & (0.104) \\
  \quad IE (\%) & -1.3 & 9.6 & 13.7 & 3.8 \\
  \addlinespace
  Compliant & -0.313$^{***}$ & 0.135 & -0.245$^{**}$ & -0.380$^{**}$ \\
  \quad SE & (0.039) & (0.104) & (0.108) & (0.150) \\
  \quad IE (\%) & -26.8 & 14.4 & -21.7 & -31.6 \\
  \addlinespace
  Non-compliant & 0.132$^{***}$ & 0.031 & 0.289$^{**}$ & 0.258$^{*}$ \\
  \quad SE & (0.050) & (0.078) & (0.113) & (0.137) \\
  \quad IE(\%) & 14.1 & 3.2 & 33.5 & 29.4 \\
  \addlinespace
  Diff. (NC $-$ C) & 0.444$^{***}$ & -0.104 & 0.534$^{***}$ & 0.637$^{***}$ \\
  \quad SE & (0.062) & (0.134) & (0.156) & (0.205) \\
  \quad IE (\%) & 55.9 & -9.8 & 70.5 & 89.2 \\
  \bottomrule
  \end{tabular}%
  }\\[6pt]
  \end{minipage}
  \begin{minipage}{\columnwidth}\vspace{2pt}
  \footnotesize \textit{Notes:} IE stands for implied percent effect $100(e^{\beta}-1)$. Study~1 is estimated on 24 stacks / 45 state clusters (3,440,667 obs., total adult consumption model; 5,611,878 obs., compliance model) clustered by state. Study~2 is estimated on 500 age-gate and 163 geo-block stacks, 4,321 devices total (39,729 obs., total adult consumption model; 69,511 obs., compliance model), clustered by device. \\ $^{*}p<0.10$, $^{**}p<0.05$, $^{***}p<0.01$.
  \end{minipage}
\caption{Effects of age-verification enforcement on adult content consumption and circumvention.}
  \label{tab:main-results}
\end{table}

\paragraph{Interactive detection increases measurement precision.}
Recent measurements of AV mechanisms have relied on the identification of AV-provider scripts in a rendered DOM~\cite{minocha2026papers}. However, we find that this approach (which we refer to as ``AV provider-based detection'') may not reveal the restriction a visitor actually encounters.
We manually compared our interactive measurements with those of Minocha et al.~\cite{minocha2026papers}, whose study identified AV-provider scripts and used Texas, Georgia, and New York as vantage points. Across the websites in both studies, we compared 153 (site, state) outcomes: 72 in Texas, 72 in Georgia, and 9 in New York (Table~\ref{tab:pp}). In 118 cases, we found that the provider-based method detected 26 but missed 92. In 17 cases, their provider-based approach found an age gate where there was none (15) or where there was a geo-block (2). In 9 cases, they identified an age verification gate where it was unclear whether one existed, given that the website required account registration/login. In New York, where no AV law was in effect, the provider-based detection flagged nine websites as having a provider, though we encountered no age-verification gate on any of them. These discrepancies highlight the need to use an interactive browsing approach when auditing the existence of AV gates, since it provides a more precise measure of whether and how access is restricted in practice.

\subsection{Effects of Age Verification Laws}

\paragraph{AV laws redirect rather than reduce consumption.}
Study~1 estimates the effect of AV laws on consumption. If the laws deterred adult content consumption, total consumption should fall after their enactment. Instead, the estimated change is statistically indistinguishable from zero (\SoneATTMain, $p=\SoneATTMainP$; see Table~\ref{tab:main-results}). We detect no reduction in how much adult content users consume, consistent with our first hypothesis (\textbf{H1}).

The aggregate result, however, conceals a large change in the sites where that consumption occurs (Figure~\ref{fig:s1-compliance-interaction}). Consumption on compliant sites falls by 26.8\% (\SoneATTCompliant, $p<0.001$), while consumption on noncompliant sites rises by 14.1\% (\SoneATTNoncompliant, $p=\SoneATTNoncompliantP$). This widens the noncompliant--compliant consumption gap by \SoneATTDifferencePct\% (\SoneATTDifference, $p<0.001$; Table~\ref{tab:main-results}).
If users simply stopped browsing when compliant sites introduced restrictions, we would observe a decline on compliant sites without a corresponding increase elsewhere. Instead, compliant consumption falls, but noncompliant consumption rises, so total consumption remains unchanged.
Together, these results support our preregistered hypotheses that AV laws do not reduce overall adult-content consumption (\textbf{H1}), but instead displace consumption from compliant to noncompliant websites (\textbf{H2}).

\paragraph{VPNs are not a widespread response.}
If users responded to AV laws by activating VPNs, observed VPN-app activity should increase after the laws' passage. Among all devices satisfying the Study~1 observation criteria, including those with no adult-content consumption in the pre-period ($n=50{,}290$), the estimated rate of devices with any VPN activation increases by 12.9\% ($0.122$, $p=0.139$), while total activation volume changes by $-2.3\%$ ($-0.023$, $p=0.894$). That is, neither the number of devices opening VPN apps nor the total number of activations is statistically significant. In raw terms, the share of treated device-weeks with a VPN activation rises from 0.49\% to 0.71\% after the laws, compared with an increase from 0.53\% to 0.57\% in control states.

Because our third hypothesis (\textbf{H3}) anticipates a stronger response among users who previously consumed adult content, we re-estimate the same specification for that subgroup ($n=33{,}417$). The estimated rate of devices with any VPN activation increases by 17.2\% ($0.159$, $p=0.189$), while total activation volume increases by 1.8\% ($0.017$, $p=0.936$). Neither estimate is statistically distinguishable from zero. Raw weekly activation rates similarly rise from 0.65\% to 1.00\% in treated states and from 0.70\% to 0.73\% in control states. Although the point estimate for any activation is somewhat larger among prior consumers, we find no statistically detectable increase in either sample and no evidence of a differential response. These results do not support \textbf{H3}. More importantly, any effect is small in absolute terms. After the laws, devices in treated states opened a VPN app in only 0.71\% of device-weeks (1.00\% among prior consumers). Even at the upper end of the 95\% confidence interval for all devices ($-3.9\%$ to $32.7\%$), the laws would account for less than 0.2 percentage points of this activity. We therefore find no evidence of the widespread turn to VPNs that critics anticipated.

\begin{figure*}[t]
    \centering
    \includegraphics[width=\textwidth,trim=0 0 0 0,clip]{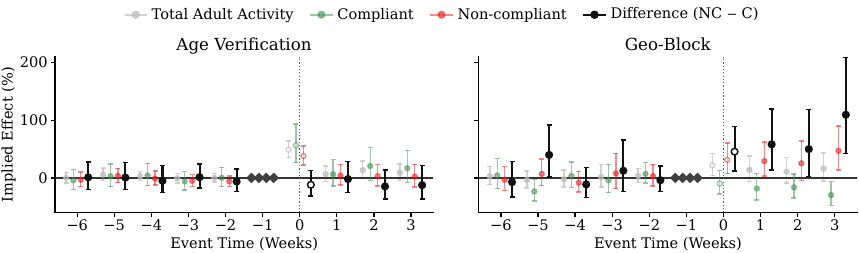}
    \caption{Consumption following an age verification or geo-block encounter
    (Study~2). Both mechanisms leave total adult consumption approximately unchanged,
    but only geo-blocking redirects consumption from compliant to noncompliant
    sites. The reference period is $e=-1$; post-period averages exclude the
    mechanically elevated encounter week ($e=0$).}
    \label{fig:s2-event-study}
\end{figure*}

\paragraph{Geo-blocks drive the redistribution.}
Study~1 measures the response to a law, but users encounter a mixture of compliance mechanisms after AV laws come into effect. Study~2 separates users according to their first observed encounter with age verification or a geo-block.
If the two mechanisms produced the same behavioral response, their estimates should be similar (see Table~\ref{tab:main-results}). At the aggregate level, they are: total consumption changes by 9.6\% after age verification (\StwoAgegateMain, $p=\StwoAgegateMainP$) and 13.7\% after a geo-block (\StwoGeoblockMain, $p=\StwoGeoblockMainP$). Neither change is statistically distinguishable from zero, and the difference between arms is only 3.8\% (\StwoGeominusageMain, $p=\StwoGeominusageMainP$). Similar to Study~1, encounters with age verification and geo-block barriers do not lead to lower adult content consumption.

The effects of each gate type on the composition of that consumption, however, differ sharply (Figure~\ref{fig:s2-event-study}).
After age verification, compliant-site consumption changes by 14.4\% (\StwoAgegateCompliant, $p=\StwoAgegateCompliantP$), while noncompliant-site consumption changes by 3.2\% (\StwoAgegateNoncompliant, $p=\StwoAgegateNoncompliantP$). Neither estimate is distinguishable from zero, and the relative gap between them is also null (\StwoAgegateDifference, $p=\StwoAgegateDifferenceP$). When users are given a path to verify their age, they do not detectably migrate toward noncompliant sites.
After a geo-block, compliant-site consumption falls by 21.7\% (\StwoGeoblockCompliant, $p=\StwoGeoblockCompliantP$), while noncompliant-site consumption rises by 33.5\% (\StwoGeoblockNoncompliant, $p=\StwoGeoblockNoncompliantP$). The resulting shift toward noncompliant sites is 70.5\% (\StwoGeoblockDifference, $p=\StwoGeoblockDifferenceP$).

The contrast between mechanisms is itself large: geo-blocking produces an 89.2\% greater noncompliant--compliant shift than age verification (\StwoGeominusageDifference, $p=\StwoGeominusageDifferenceP$). The evidence therefore suggests geo-blocking drives the redistribution observed after AV laws come into effect. Users who can verify their age largely remain with compliant services, while users who are denied access seem to move elsewhere.

We note that the coefficient at $e=0$ is positive in both arms. This is expected: users in treated states have a higher chance of encountering an age verification or geo-block in a week when adult activity is elevated, relative to the reference period. We therefore exclude $e=0$ from post-period averages, which are calculated over $e\in\{1,2,3\}$. Furthermore, we identified 315 unique websites one minute before an age verification gate encounter and 71 unique websites before a geo-block encounter. Thus, we believe that these behavioral responses are not driven by a specific---or small group---of adult websites.

\paragraph{Most barriers do not end consumption.} We descriptively examine whether, after an age verification or geo-block encounter, a device continues to have any adult content activity. If age verification caused most users to quit browsing adult content, subsequent activity should be uncommon. Instead, 79.4\% of age-verification encounters that occur when browsing adult websites are followed by sustained adult-content browsing ($n=4{,}141$). After a geo-block, the continuation rate is higher, at 86.4\% ($n=1{,}548$).

For many devices, we cannot attribute which website in the browsing history triggered age verification. On top of that, using browsing data alone, we cannot tell whether a device actually underwent verification. However, for $1{,}141$ devices we have the referrer field that led them to the age verification website. Of these, we find that 63.9\% of devices continued browsing the website (i.e., opening new pages) after visiting the site that triggered verification, suggesting a successful verification. These results, alongside our estimates in Study~2's specification, suggest that offering a path through the barrier retains users, while denying access redirects them.

\subsection{Robustness}
\label{sec:robustness}

We conduct five sets of robustness checks. First, we assess covariate balance between treated and comparison devices in Study~1 and before and after matching in Study~2. Second, we estimate the Study~1 specification using non-adult browsing as a placebo outcome. Non-adult browsing changes by only \SonePlaceboATTPct\%, compared with the \SoneATTDifferencePct\% shift between noncompliant and compliant adult websites, which allows us to rule out any general changes in consumption patterns. Third, we vary the event-time reference period while holding all other parameters fixed. The displacement results are consistent across each re-estimation. When the reference period is ($e=-1$), total adult consumption falls by 3.8\% ($p<0.05$) given that consumption was slightly elevated in that week (Figure~\ref{fig:s1-compliance-interaction}), possibly as users browsed more in anticipation of upcoming restrictions. Fourth, we re-estimate both studies while excluding each contributing state in turn and find that no single state drives the results. Fifth, we re-estimate the compliance specifications under stricter definitions of website compliance and find that displacement in Study~1 increases while the contrast between geo-blocks and age gates in Study~2 remains significant. The methodological details and comprehensive results are available in Appendix~\ref{apx:robustness}.

\section{Limitations}
\label{sec:limitations}

\paragraph{Scope of the findings.}
Our results evaluate how AV laws reshape observed adult-content consumption among adults, not minors, whom these laws are intended to protect. Although our data cannot establish whether minors respond similarly, our results complement existing research as discussed in \S\ref{sec:discussion}.

\paragraph{Panel composition.}
Two dimensions of panel composition could influence generalizability: household income and mobile operating system (OS). Among devices with reported household income, 50.5\% are associated with households reporting less than \$40,000 annually, below the national median~\cite{census2025income}. StatCounter reports Android at 40.39\% of mobile OS web consumption in July 2026~\cite{statcounter2026usmobileos}. It is unclear whether these two dimensions would modulate the effect of age verification laws on behavior. Furthermore, participants who consent to participate in a passive measurement study may care less about privacy, and thus are more willing to comply with age verification mechanisms. %

\paragraph{Measure of compliance.}
Our measure of compliance is optimistic in two respects. First, we measure websites in April 2026 and therefore cannot establish that a website classified as compliant had already implemented its mechanism when a law took effect. Second, account walls constitute 57\% of compliant websites, and we count them as compliant even though we cannot verify whether age assurance occurs after account creation. This latter choice biases our estimated displacement downward: if some websites we classify as compliant in fact permit unrestricted access, consumption on those websites is attributed to the compliant rather than noncompliant group. Reclassifying account walls as noncompliant, or requiring compliance in every AV-law state, increases the Study~1 displacement estimate and leaves the Study~2 contrast between geo-blocks and age gates significant (Appendix~\ref{apx:compliance-definitions}). A more consequential threat would arise if websites systematically complied when laws took effect but subsequently reverted to noncompliance, causing our 2026 measurements to misclassify previously compliant websites as noncompliant. We have no evidence this has occurred.

\paragraph{Measure of VPN activity.}
The VPN results are limited to foreground VPN-app activation activity, not installation, tunnel state, background operation, or whether a particular visit was routed through a VPN. While we find no statistically detectable change in app activations, we cannot rule out circumvention that does not produce this signal.

\paragraph{Verification methods.} While we contrasted the effect of geo-blocking versus age verification writ large, we did not contrast specific verification methods (e.g., ID verification versus biometric estimation, etc.), because providers such as Yoti offer several and the URLs we observe do not consistently reveal which one a visitor used. Panels that record the verification flow itself could enable such comparisons.

\paragraph{Automated browsing.} We crawl with an automated, headless browser, which sites may detect and treat differently from a human visitor. We use stealth patches to disable automation flags. Because we did not bypass human verification checks, we excluded sites that returned a bot challenge (781 of 47{,}400 pairs, or 1.6\%, across 29 sites). While exclusion of these sites resulted in reduced coverage, they did not constitute a meaningful portion of traffic and thus do not significantly affect our findings. A residual concern is that sites could silently serve our crawler different content than a human visitor. Our manual validation  (\S\ref{sec:validation}) tests for this by comparing our labels with direct visits through the same state's proxy.

\section{Discussion}
\label{sec:discussion}

AV laws do not act directly on browsing behavior. Websites translate their legal obligations into different access conditions, and those implementation choices determine what visitors can do next. Study~1 finds no statistically detectable change in total adult-content consumption or VPN use, but substantial redistribution from compliant to noncompliant websites. Study~2 helps explain why: this redistribution is concentrated after geo-blocks, which remove the requested website as an option, rather than age-verification gates, which preserve a path to access.

\paragraph{Preserving access changes how devices adapt.}
When a device encounters a restriction, the observed browsing can end, move elsewhere, continue through verification, or be routed through a circumvention tool. Geographic blocking resembles the takedowns and deplatforming events studied in prior work: the requested service becomes unavailable, and continued demand must either move, circumvent the restriction, or disappear. Studies of darkweb marketplace seizures and efforts to deplatform extremist and misinformation communities show that online activity often reconstitutes across alternative services and infrastructure~\cite{soska2015marketplaces,hortaribeiro2023parler,vu2024noeasywayout}.

The AV setting provides a comparison that the takedown literature generally lacks. A geographic block removes the requested website, whereas an age-verification gate preserves access for visitors who complete the required process. Comparing these mechanisms within the same regulatory setting helps distinguish displacement caused by removing a service from the response to friction imposed while that service remains available. Our results reflect this distinction. Following an age-verification encounter, we find no statistically detectable change in consumption across website groups. Moreover, 79.4\% of age verification encounters are followed by additional adult-content activity. Among the 1,141 devices for which we identified which adult site referred the device into a verification process, 63.9\% appear to verify, given that they continue on the same website afterward. Thus, most gate encounters do not end adult browsing; given the option, many users seem to verify. Geo-blocks, on the other hand, seem to significantly push consumption toward noncompliant sites.

A friction-based account helps explain these differences. Verification imposes an immediate cost, but so do finding a substitute, abandoning the activity, or activating a circumvention tool. The relative cost of verification may be especially low when a visitor already has an account, subscription, saved library, purchase history, or relationship with creators on the requested website. Consistent with this explanation, Agarwal et al. find that the open-access website xHamster lost approximately 48\% of its visits after adopting verification, whereas websites already requiring registration or payment lost roughly 14--15\%; OnlyFans and Stripchat showed little visible contraction~\cite{agarwal2026ageverification}. Lin et al. similarly find that completion ranges from 18--27\% for government-ID methods to 51\% for facial estimation and 86--99\% for lower-friction methods~\cite{lin2026proveage}. Behavioral responses therefore depend not simply on whether verification exists, but on the additional burden it creates relative to continuing or switching.

\paragraph{Implications for minors.}
Our panel covers only adults, but our findings complement emerging evidence on minors. Age gates did not appear to deter adults, who can pass them. Minors cannot truthfully do so. An age gate may therefore function for minors much like a geo-block does for adults, which in our study induced substitution towards noncompliant websites. Recent evidence from the UK is consistent with this hypothesis. Using passive browsing measurements of 701 children aged 8--14 over a 28-day period after age checks became mandatory, Ofcom observed that some children appeared to move between restricted websites in search of unrestricted alternatives~\cite{ofcom2026ageassurance}.

The relative costs of substitution and circumvention may also vary with age. Although we observed too few VPN activations to reliably compare compliance mechanisms, we hypothesize that geo-blocks induce greater circumvention among adults than age gates. By the same reasoning, we would expect age gates to induce greater circumvention among minors than adults. Ofcom reports that 31\% of 16--17-year-olds used a VPN in the preceding six months, compared with 16\% of 11--12-year-olds~\cite{ofcom2026ageassurance}. One possible explanation for this disparity is that, for minors, the perceived cost of circumvention decreases with age. Younger minors may lack the technical familiarity or device permissions needed to install and configure a VPN, whereas searching for an unrestricted website requires little additional effort. Older minors may possess greater technical expertise or already have a VPN configured for other purposes, lowering the cost of circumvention relative to substitution. Adults can weigh the relative cost of an additional option---completing age verification. Future research should therefore examine how the relative costs of verification, circumvention, and substitution vary with age, moving beyond the binary distinction between minors and adults. More broadly, Ofcom's descriptive evidence on minors complements our causal evidence on adults. Together, they suggest that age verification may induce substitution and circumvention among minors for the same reasons that geo-blocking induces substitution among adults.

\paragraph{Implications for policymakers.}
The redistribution observed in Study~1 occurs in a market with incomplete compliance. Only 28\% of reachable websites consistently implement a compliance mechanism across states with AV laws, while another 7.7\% restrict access in some states but not others. This leaves close substitutes available when a device encounters a restriction, helping explain why compliant-site consumption declines while noncompliant-site consumption rises. Increasing the burden on websites that already comply, without reaching the alternatives to which browsing can shift, may intensify redistribution rather than reduce consumption. These results suggest that effective age verification may require shifting enforcement upstream (e.g., at the device level), where restrictions can apply across websites more equitably.

Uneven compliance also makes enforcement reach a central policy question. Texas sued Aylo before Pornhub blocked access in the state~\cite{txag-aylo,texasag2025pornhub}, while Florida alleged that XVideos made no changes after compliance demands and later sued its operator~\cite{floridaag2025webgroup}. In our measurement, we find a geographic block for Pornhub in Texas but no active restriction for XVideos in Florida. These illustrate that a formal legal requirement does not necessarily create a restriction visitors experience and that different companies have different risk calculations; some seem undeterred by existing and potential repercussions. It remains unclear whether the threat of enforcement and the severity of penalties are sufficient to deter noncompliance, and whether differences in penalties across states help explain the geographic variation in compliance we observe.

Policy evaluation must therefore measure which websites actually restrict access, which mechanisms they adopt, and which alternatives remain available. We find that the presence of AV-related code in a rendered DOM is insufficient because provider code may be present without restricting access, while active barriers may appear only after interaction~\cite{minocha2026papers}. Thus, we show that state-specific, interactive measurement is necessary to determine a law's practical reach.

These findings also have implications for AV design. Preserving access after verification avoids the displacement associated with geographic blocking, but that path must minimize repeated effort and sensitive-data disclosure while remaining resistant to realistic bypasses~\cite{liu2026adequately,lavermicocca2026x-rated}. Device- or account-based age assurance may help by allowing a device to disclose an age-threshold assertion without repeatedly transmitting identity documents or biometric data to individual websites, an approach Aylo has promoted~\cite{aylo2025devicebased}.

Finally, we do not directly test whether noncompliant websites are less safe. Critics argue that displacement may expose visitors to weaker moderation, security, and privacy practices, but existing research does not establish whether these risks systematically differ by how law-abiding a website is~\cite{maris2020tracking,vallina2019tales}. Combining longitudinal compliance measurements with direct measures of security, privacy, and content governance is an important direction for future work.

\section{Conclusion}
\label{sec:conclusion}

We combine four years of observed mobile browsing with state-specific, interactive measurements of 948 adult websites to evaluate how AV laws change behavior. Across 24 US states, we find no statistically detectable change in total adult-content consumption or observed VPN activation after AV laws came into effect. Instead, browsing shifts from compliant to noncompliant websites. Our encounter-level evidence helps explain why: age-verification gates generally preserve same-site browsing, whereas geo-blocks redirect it.

These results show that the effects of AV laws depend not only on statutory requirements, but also on market coverage and website implementation. Policies that induce prominent websites to withdraw while leaving close substitutes accessible can redirect browsing toward the very services critics consider less safe. Evaluating digital regulation therefore requires measuring the access conditions that devices actually encounter, not simply the rules websites nominally face.

\cleardoublepage
\appendix
\phantomsection
\section*{Ethical Considerations}
\label{sec:ethics}

\paragraph{Panel Data on Adult Content Consumption.}
The Comscore mobile panel records device-level browsing activity through passive metering software installed with panelist consent. Each unit of analysis is best understood as a device rather than a verified individual: a person may operate multiple devices, and a device may be shared. Results are reported at the device or device-week level. No result in this paper characterizes or identifies the behavior of a specific person. Demographic covariates (age, gender, household income/size, region) are self-disclosed and used only for panel-composition description and covariate balance in matching, never to re-identify a device. We make no attempt to link a device ID to an external identity, IP address, or account.

We did not recruit or interact with any human participants and were not involved in the collection of the data. The Comscore data is hosted and maintained by a dedicated data infrastructure team at our institution and has undergone IRB and legal review. All access to the Comscore panel occurred within a secure, access-controlled environment under the terms of a data use agreement.  The benefits of working with these data are that policy debate over age-verification laws currently lacks empirical evidence of behavioral response and measuring this response requires ecologically-valid data. Similar data collection efforts have been put forward by the academic community to study users' security and privacy preferences in ecologically-valid settings \cite{forget2014sbo,intob}.

\paragraph{Financial Incentives and Sensitive Data.}
Participants provided informed consent to enroll in the Comscore panel and to have their data used for analyses, including academic research. Participants received monetary compensation and were free to withdraw at any point. As with other forms of compensated research, financial incentives may influence both who participates and what participants are willing to disclose. For instance, research on Prolific finds that the minimum compensation participants are willing to accept is tied to their socioeconomic characteristics~\cite{aksoy2025unlocking}. Moreover, privacy decisions are context-dependent, and immediate financial rewards can outweigh uncertain, delayed privacy costs~\cite{acquisti2015privacy,acquisti2016economics}. Financial incentives may exert disproportionate influence on lower-income participants, potentially leading them to accept privacy risks they would otherwise decline. Among devices with reported household income, 50.5\% report earning less than \$40,000 annually. Furthermore, the passive and longitudinal nature of data collection may make it difficult for participants to anticipate subsequent uses of their data. While we cannot assess the extent to which financial considerations influenced enrollment or whether participants anticipated this particular use of their data, we sought to minimize the additional privacy risks introduced by our analysis through the safeguards described above. We discuss the implications of participant self-selection for the generalizability of our findings in \S\ref{sec:limitations}.

\paragraph{Automated Observation of Site-level Compliance Mechanisms.}

To limit the measurement's impact on the sites crawled, each site received 50 total visits across the entire data collection effort, distributed across US states. This is well within the range of ordinary incidental traffic for any of these domains. Upon visiting the page, our crawler dismissed modals (e.g., self-attestation popups) and attempted to trigger age-verification prompts with interactions of depth one. However, we did not submit forms or create accounts. We also did not attempt to defeat, circumvent, or pass through any verification or bot-detection mechanisms, such as CAPTCHAs. We did not save content from these websites aside from HTML data (to extract signals of compliance mechanisms) and screenshots (for manual verification). Members of the team consented in advance to the possibility of encountering explicit content. The data is access-controlled and held in a secured environment. The released artifact contains only the derived labels and their signals.

\paragraph{Residential Proxy Usage.} This study required proxies that reliably geolocate to each US state. Residential proxies are standard for this kind of measurement and have been implemented in prior research~\cite{jueckstock2021towards,mcdonald2018403}, but such use raises two ethical concerns: how some source their residential IP address pools~\cite{talos-proxyware} and the possibility that visits to adult websites may be attributed to the residential IP holder. We judged the incremental legal risk from our traffic to be limited because the crawler requested only publicly available landing pages, did not bypass access controls or knowingly seek illegal content, and adults' access to adult content is generally protected under US law~\cite{sc-paxton}.
Before relying on residential proxies we tested the fidelity of datacenter proxies (see Appendix~\ref{apx:datacenter-test}). Because the geolocation accuracy of datacenter proxies was unsuitable for this study, we chose to use residential proxies. We selected Oxylabs as a provider given that they provide a guide to ethical proxy procurement that emphasizes user awareness, consent, and compensation~\cite{oxylabs-ethics}. However, we are not able to verify these claims.

\paragraph{Compliance Determination.} Throughout the paper we describe site-level classifications as \emph{observed compliance behavior}. This classification reflects a technical signal based on observable indicators such as identity verification prompts, account walls, and geo-blocking. It is an empirical construct for the purposes of measuring consumption substitution and should not be interpreted as a legal determination of any website's compliance status under applicable law. A site classified as ``non-compliant'' or as presenting no age verification or block in a given state may in fact be exempt from that state's law, may have determined the statute does not apply to it, may be subject to ongoing litigation, or may simply not yet have updated its practices.

\cleardoublepage

\section*{Open Science}
\label{apx:open_science}

This paper relies on two categories of artifacts with different sharing constraints. The Comscore mobile panel data underlying our estimates are proprietary and were accessed under a restricted-access data use agreement through our institution's infrastructure. The terms of this agreement do not permit redistribution of individual-level device, session, or traffic records, and this restriction cannot be lifted by the authors. All other artifacts needed to evaluate the paper's core contributions---analysis code, self-collected data, and derived aggregate outputs---are available at: \url{https://doi.org/10.5281/zenodo.25069112}.

\paragraph{Pre-registration.} Our main hypotheses were pre-registered prior to accessing the data and are available at: \url{https://doi.org/10.17605/OSF.IO/M8WXN}. We note one deviation from the preregistered analysis plan: the preregistration specified the Callaway and Sant'Anna (CS) estimator as primary. Our final specification instead uses a stacked difference-in-differences design estimated via Poisson pseudo-maximum-likelihood. This deviation was necessary because the CS estimator is not compatible with PPML, which our outcome variables require given their count/duration structure and skew towards zero. This information was not available to us at the time of pre-registration since we had not yet observed the data. All other aspects of the analysis follow the preregistered plan.

\bibliographystyle{plainurl}
\bibliography{paper}

\begin{thebibliography}{10}

\bibitem{acquisti2015privacy}
Alessandro Acquisti, Laura Brandimarte, and George Loewenstein.
\newblock Privacy and human behavior in the age of information.
\newblock {\em Science}, 347(6221):509--514, 2015.
\newblock \href {https://doi.org/10.1126/science.aaa1465}
  {\path{doi:10.1126/science.aaa1465}}.

\bibitem{acquisti2016economics}
Alessandro Acquisti, Curtis~R. Taylor, and Liad Wagman.
\newblock The economics of privacy.
\newblock {\em Journal of Economic Literature}, 54(2):442--492, June 2016.
\newblock \href {https://doi.org/10.1257/jel.54.2.442}
  {\path{doi:10.1257/jel.54.2.442}}.

\bibitem{agarwal2026ageverification}
Saharsh Agarwal, Uttara~M. Ananthakrishnan, Leonardo Madio, Matthew~F.
  Mitchell, Martin Quinn, and Carlo Reggiani.
\newblock Are you 18? {Age} verification and adult-only consumption in the
  {US}.
\newblock SSRN Working Paper, April 2026.
\newblock pp. 1--25.
\newblock \href {https://doi.org/10.2139/ssrn.6619018}
  {\path{doi:10.2139/ssrn.6619018}}.

\bibitem{aksoy2025unlocking}
Billur Aksoy and Saggi Nevo.
\newblock Unlocking insights into {Prolific}: Research implications,
  participant behavior and motivations.
\newblock Working Paper 5203748, SSRN, 2025.
\newblock URL: \url{https://ssrn.com/abstract=5203748}, \href
  {https://doi.org/10.2139/ssrn.5203748} {\path{doi:10.2139/ssrn.5203748}}.

\bibitem{aylo2025devicebased}
{Aylo}.
\newblock Age verification + device-based solution.
\newblock Fact Sheet, 2025.
\newblock URL:
  \url{https://www.aylo.com/assets/files/age_verification_fact_sheet.pdf}.

\bibitem{aylo2026announcement}
{Aylo}.
\newblock Statement by {Aylo} on age assurance in the {United Kingdom}.
\newblock Aylo Newsroom, 2026.
\newblock January 27, 2026 statement; accessed August 18, 2026.
\newblock URL:
  \url{https://www.aylo.com/newsroom/aylo-upgrades-age-assurance-methods-in-united-kingdom/}.

\bibitem{tvl}
{BitWrecker}.
\newblock Archived {VPN} comparison spreadsheet.
\newblock GitHub repository, 2016.
\newblock Includes ``That One Privacy Guy's VPN Comparison Chart''; accessed
  August 18, 2026.
\newblock URL:
  \url{https://github.com/BitWrecker/Archived-VPN-Comparison-Spreadsheet}.

\bibitem{blake2019age}
Pandora Blake.
\newblock Age verification for online porn: More harm than good?
\newblock {\em Porn Studies}, 6(2):228--237, 2019.
\newblock \href {https://doi.org/10.1080/23268743.2018.1555054}
  {\path{doi:10.1080/23268743.2018.1555054}}.

\bibitem{brown2026online}
Matthew Brown, Emily~J. Davis, and Devin~G. Pope.
\newblock Can online activity be regulated? {Evidence} from adult websites.
\newblock Working Paper 35322, National Bureau of Economic Research, June 2026.
\newblock \href {https://doi.org/10.3386/w35322} {\path{doi:10.3386/w35322}}.

\bibitem{talos-proxyware}
Edmund Brumaghin and Vitor Ventura.
\newblock Attracting flies with {Honey(gain)}: Adversarial abuse of proxyware.
\newblock Cisco Talos Intelligence Group, 2021.
\newblock
  \url{https://blog.talosintelligence.com/2021/08/proxyware-abuse.html}.

\bibitem{callaway2021difference}
Brantly Callaway and Pedro~HC Sant’Anna.
\newblock Difference-in-differences with multiple time periods.
\newblock {\em Journal of Econometrics}, 225(2):200--230, 2021.
\newblock \href {https://doi.org/10.1016/j.jeconom.2020.12.001}
  {\path{doi:10.1016/j.jeconom.2020.12.001}}.

\bibitem{cengiz2019effect}
Doruk Cengiz, Arindrajit Dube, Attila Lindner, and Ben Zipperer.
\newblock The effect of minimum wages on low-wage jobs.
\newblock {\em The Quarterly Journal of Economics}, 134(3):1405--1454, 2019.
\newblock \href {https://doi.org/10.1093/qje/qjz014}
  {\path{doi:10.1093/qje/qjz014}}.

\bibitem{chandrasekharan2017cantstay}
Eshwar Chandrasekharan, Umashanthi Pavalanathan, Anirudh Srinivasan, Adam
  Glynn, Jacob Eisenstein, and Eric Gilbert.
\newblock You can't stay here: The efficacy of {Reddit}'s 2015 ban examined
  through hate speech.
\newblock {\em Proceedings of the ACM on Human-Computer Interaction},
  1(CSCW):31:1--31:22, 2017.
\newblock \href {https://doi.org/10.1145/3134666} {\path{doi:10.1145/3134666}}.

\bibitem{eucouncil1998protection}
{Council of the European Union}.
\newblock Council recommendation 98/560/{EC} of 24 {September} 1998 on the
  development of the competitiveness of the {European} audiovisual and
  information services industry by promoting national frameworks aimed at
  achieving a comparable and effective level of protection of minors and human
  dignity.
\newblock Official Journal of the European Communities, L 270, September 1998.
\newblock URL: \url{https://data.europa.eu/eli/reco/1998/560/oj}.

\bibitem{eltaher2025digital}
Fatmaelzahraa Eltaher, Rahul~Krishna Gajula, Luis Miralles-Pechu{\'a}n,
  Christina Thorpe, and Susan McKeever.
\newblock The digital loophole: Evaluating the effectiveness of child age
  verification methods on social media.
\newblock In {\em Proceedings of the 11th International Conference on
  Information Systems Security and Privacy (ICISSP 2025) - Volume 2}, pages
  213--222. SciTePress, 2025.
\newblock \href {https://doi.org/10.5220/0013248300003899}
  {\path{doi:10.5220/0013248300003899}}.

\bibitem{esafety2026adultcontent}
{eSafety Commissioner}.
\newblock Accessing online porn and adult content, 2026.
\newblock Australian Government.
\newblock URL:
  \url{https://www.esafety.gov.au/industry/codes/faq-access-to-online-porn-and-other-adult-content}.

\bibitem{forget2014sbo}
Alain Forget, Saranga Komanduri, Alessandro Acquisti, Nicolas Christin,
  Lorrie~Faith Cranor, and Rahul Telang.
\newblock Security behavior observatory: Infrastructure for long-term
  monitoring of client machines.
\newblock Technical Report CMU-CyLab-14-009, Carnegie Mellon University CyLab,
  July 2014.
\newblock \href {https://doi.org/10.1184/R1/6468056}
  {\path{doi:10.1184/R1/6468056}}.

\bibitem{sec2025ageverification}
{Free Speech Coalition}.
\newblock Status update: State age verification legislation, 2025.
\newblock URL:
  \url{https://action.freespeechcoalition.com/age-verification-resources/state-avs-laws/}.

\bibitem{goldfarb2011privacy}
Avi Goldfarb and Catherine~E. Tucker.
\newblock Privacy regulation and online advertising.
\newblock {\em Management Science}, 57(1):57--71, 2011.
\newblock \href {https://doi.org/10.1287/mnsc.1100.1246}
  {\path{doi:10.1287/mnsc.1100.1246}}.

\bibitem{goodman2021difference}
Andrew Goodman-Bacon.
\newblock Difference-in-differences with variation in treatment timing.
\newblock {\em Journal of Econometrics}, 225(2):254--277, 2021.
\newblock \href {https://doi.org/10.1016/j.jeconom.2021.03.014}
  {\path{doi:10.1016/j.jeconom.2021.03.014}}.

\bibitem{hjort2019arrival}
Jonas Hjort and Jonas Poulsen.
\newblock The arrival of fast internet and employment in {Africa}.
\newblock {\em American Economic Review}, 109(3):1032--1079, 2019.
\newblock \href {https://doi.org/10.1257/aer.20161385}
  {\path{doi:10.1257/aer.20161385}}.

\bibitem{hortaribeiro2023parler}
Manoel Horta~Ribeiro, Homa Hosseinmardi, Robert West, and Duncan~J. Watts.
\newblock Deplatforming did not decrease {Parler} users' activity on fringe
  social media.
\newblock {\em PNAS Nexus}, 2(3):pgad035, 2023.
\newblock \href {https://doi.org/10.1093/pnasnexus/pgad035}
  {\path{doi:10.1093/pnasnexus/pgad035}}.

\bibitem{houbron2022pornography}
Dimitri Houbron.
\newblock For an assessment of the means and provisions to combat children's
  exposure to pornographic content.
\newblock Technical Report 15494, Parliamentary Assembly of the Council of
  Europe, 2022.
\newblock URL: \url{https://pace.coe.int/en/files/29890/html}.

\bibitem{jueckstock2021towards}
Jordan Jueckstock, Shaown Sarker, Peter Snyder, Aidan Beggs, Panagiotis
  Papadopoulos, Matteo Varvello, Benjamin Livshits, and Alexandros Kapravelos.
\newblock Towards realistic and reproducible web crawl measurements.
\newblock In {\em Proceedings of the Web Conference 2021}, WWW, page 80–91,
  New York, NY, USA, 2021. Association for Computing Machinery.
\newblock \href {https://doi.org/10.1145/3442381.3450050}
  {\path{doi:10.1145/3442381.3450050}}.

\bibitem{keen2020exposing}
Caroline Keen, Alan France, and Ronald Kramer.
\newblock Exposing children to pornography: How competing constructions of
  childhood shape state regulation of online pornographic material.
\newblock {\em New Media \& Society}, 22(5):857--874, 2020.
\newblock \href {https://doi.org/10.1177/1461444819872539}
  {\path{doi:10.1177/1461444819872539}}.

\bibitem{census2025income}
Melissa Kollar and Zach Scherer.
\newblock Income in the {United States}: 2024.
\newblock Technical Report P60-286, U.S. Census Bureau, September 2025.
\newblock URL:
  \url{https://www.census.gov/library/publications/2025/demo/p60-286.html}.

\bibitem{krislov_ginzburg_1968}
Samuel Krislov.
\newblock From {Ginzburg} to {Ginsberg}: {The} {Unhurried} {Children}'s {Hour}
  in {Obscenity} {Litigation}.
\newblock {\em The Supreme Court Review}, 1968:153--197, January 1968.
\newblock URL:
  \url{https://www.journals.uchicago.edu/doi/10.1086/scr.1968.3108772}, \href
  {https://doi.org/10.1086/scr.1968.3108772}
  {\path{doi:10.1086/scr.1968.3108772}}.

\bibitem{lang2026ageverification}
David Lang, Benjamin Listyg, Brennah~V. Ross, Anna~V. Musquera, and Zeve
  Sanderson.
\newblock Age verification and public adaptation: A pre-registered synthetic
  control multiverse.
\newblock {\em Journal of Law \& Empirical Analysis}, 3(1):23--50, 2026.
\newblock \href {https://doi.org/10.1177/2755323X251415424}
  {\path{doi:10.1177/2755323X251415424}}.

\bibitem{lavermicocca2026x-rated}
Simone Lavermicocca, Michele Carminati, and Stefano Longari.
\newblock X-rated compliance theater: An empirical evaluation of {European} age
  verification systems in adult websites.
\newblock In {\em 35th USENIX Security Symposium (USENIX Security 26)}. USENIX
  Association, 2026.
\newblock URL:
  \url{https://www.usenix.org/conference/usenixsecurity26/presentation/lavermicocca},
  \href {https://arxiv.org/abs/2606.08667} {\path{arXiv:2606.08667}}.

\bibitem{lin2026proveage}
Yanzi Lin, Cheng Zhang, Madelyne Xiao, Lorrie~Faith Cranor, and Sarah
  Scheffler.
\newblock What adults will (and won't) do to prove their age: Empirical
  evidence from a deceptive web experiment.
\newblock In {\em 35th USENIX Security Symposium (USENIX Security 26)}. USENIX
  Association, 2026.
\newblock URL:
  \url{https://www.usenix.org/conference/usenixsecurity26/presentation/lin-yanzi}.

\bibitem{liu2026adequately}
Shuang Liu and Sarah Scheffler.
\newblock Adequately tailoring age verification regulations.
\newblock In {\em Proceedings of the Symposium on Computer Science and Law},
  CSLAW, page 239–248, New York, NY, USA, 2026. Association for Computing
  Machinery.
\newblock \href {https://doi.org/10.1145/3788646.3789526}
  {\path{doi:10.1145/3788646.3789526}}.

\bibitem{la-rs-9-2800-29}
{Louisiana Legislature}.
\newblock Louisiana revised statutes, section 9:2800.29: Liability for
  publishers and distributors of material harmful to minors.
\newblock La. Acts 2022, No. 440 (H.B. 142), effective January 1, 2023, 2022.
\newblock URL:
  \url{https://law.justia.com/codes/louisiana/revised-statutes/title-9/rs-9-2800-29/}.

\bibitem{luria2025teenparent}
Michal Luria and Aliya Bhatia.
\newblock What kids and parents want: Policy insights for social media safety
  features.
\newblock Technical report, Center for Democracy \& Technology, 2025.
\newblock URL:
  \url{https://cdt.org/insights/what-kids-and-parents-want-policy-insights-for-social-media-safety-features/}.

\bibitem{maarouf2025shortform}
A.~Maarouf, K.~T. Greene, J.~N. Shapiro, S.~Feuerriegel, and M.~H. Ribeiro.
\newblock Short-form video platforms drive mobile overuse.
\newblock \url{https://osf.io/preprints/socarxiv/nge76_v1}, October 2025.
\newblock Preprint, SocArXiv.

\bibitem{madio2026asymmetric}
Leonardo Madio, Matthew~F. Mitchell, Martin Quinn, and Carlo Reggiani.
\newblock Asymmetric content moderation in search markets: The case of adult
  websites.
\newblock CESifo Working Paper 11842, CESifo, 2026.
\newblock \href {https://doi.org/10.65864/pdivjbfpzc}
  {\path{doi:10.65864/pdivjbfpzc}}.

\bibitem{maris2020tracking}
Elena Maris, Timothy Libert, and Jennifer~R. Henrichsen.
\newblock Tracking sex: The implications of widespread sexual data leakage and
  tracking on porn websites.
\newblock {\em New Media \& Society}, 22(11):2018--2038, 2020.
\newblock \href {https://doi.org/10.1177/1461444820924632}
  {\path{doi:10.1177/1461444820924632}}.

\bibitem{mcdonald2018403}
Allison McDonald, Matthew Bernhard, Luke Valenta, Benjamin VanderSloot, Will
  Scott, Nick Sullivan, J.~Alex Halderman, and Roya Ensafi.
\newblock 403 forbidden: A global view of {CDN} geoblocking.
\newblock In {\em Proceedings of the Internet Measurement Conference 2018},
  IMC, page 218–230, New York, NY, USA, 2018. Association for Computing
  Machinery.
\newblock \href {https://doi.org/10.1145/3278532.3278552}
  {\path{doi:10.1145/3278532.3278552}}.

\bibitem{m-p}
{Merriam-Webster}.
\newblock Pornography.
\newblock In \emph{Merriam-Webster.com Dictionary}, 2026.
\newblock URL: \url{https://www.merriam-webster.com/dictionary/pornography}.

\bibitem{m-comscore-markets}
{Meta}.
\newblock About {Comscore} markets.
\newblock Meta Business Help Center.
\newblock URL: \url{https://www.facebook.com/business/help/709868688063859}.

\bibitem{minocha2026papers}
Shreyas Minocha, Isaac Sheridan, Harry Oppenheimer, Paul Pearce, and Michael~A.
  Specter.
\newblock Papers, please: A first look at age verification on the web.
\newblock In {\em IEEE Symposium on Security and Privacy}, May 2026.
\newblock \href {https://doi.org/10.1109/SP63933.2026.00161}
  {\path{doi:10.1109/SP63933.2026.00161}}.

\bibitem{intob}
{National Internet Observatory}.
\newblock About the {National Internet Observatory}.
\newblock Northeastern University.
\newblock URL:
  \url{https://nationalinternetobservatory.org/about-us/index.html}.

\bibitem{ofcom2025agechecks}
{Ofcom}.
\newblock Age checks for online safety: What you need to know as a user, June
  2025.
\newblock Published June 26, 2025.
\newblock URL:
  \url{https://www.ofcom.org.uk/online-safety/protecting-children/age-checks-for-online-safety--what-you-need-to-know-as-a-user}.

\bibitem{ofcom2025heaa}
{Ofcom}.
\newblock Guidance on highly effective age assurance: For part 3 services,
  April 2025.
\newblock Published April 24, 2025.
\newblock URL:
  \url{https://www.ofcom.org.uk/online-safety/protecting-children/statement-age-assurance-and-childrens-access}.

\bibitem{ofcom2026ageassurance}
{Ofcom}.
\newblock Report on the use of age assurance, July 2026.
\newblock Published July 16, 2026.
\newblock URL:
  \url{https://assets.publishing.service.gov.uk/media/6a5770ae6d6d5c7e2845c9d0/Web-_accessible_Report_on_the_use_of_age_assurance_1.pdf}.

\bibitem{floridaag2025webgroup}
{Office of the Florida Attorney General}.
\newblock Attorney {General James Uthmeier} fights to protect children from
  online pornography; brings lawsuit against foreign and domestic porn
  distributors, August 2025.
\newblock URL:
  \url{https://www.myfloridalegal.com/newsrelease/attorney-general-james-uthmeier-fights-protect-children-online-pornography-brings}.

\bibitem{txag-aylo}
{Office of the Texas Attorney General}.
\newblock State of {Texas} v. {Aylo} {Global} {Entertainment}, {Inc.} and
  {Aylo} {USA} {Incorporated}, 2024.
\newblock URL:
  \url{https://www.texasattorneygeneral.gov/news/releases/attorney-general-ken-paxton-sues-major-pornography-distributor-violating-texas-age-verification-laws}.

\bibitem{texasag2025pornhub}
{Office of the Texas Attorney General}.
\newblock Attorney {General Ken Paxton} defends {Texas} law protecting children
  from harmful online pornography at {U.S.} {Supreme Court}, January 2025.
\newblock URL:
  \url{https://www.texasattorneygeneral.gov/news/releases/attorney-general-ken-paxton-defends-texas-law-protecting-children-harmful-online-pornography-us}.

\bibitem{brazil2025digitalchild}
{Presidência da República do Brasil}.
\newblock Lei no. 15.211, de 17 de setembro de 2025, September 2025.
\newblock Estatuto Digital da Criança e do Adolescente.
\newblock URL:
  \url{https://www.planalto.gov.br/ccivil_03/_ato2023-2026/2025/lei/l15211.htm}.

\bibitem{ramesh2022vpnalz}
Reethika Ramesh, Leonid Evdokimov, Diwen Xue, and Roya Ensafi.
\newblock {VPNalyzer}: Systematic investigation of the {VPN} ecosystem.
\newblock In {\em Network and Distributed System Security Symposium (NDSS)},
  2022.
\newblock URL:
  \url{https://www.ndss-symposium.org/wp-content/uploads/2022-285-paper.pdf},
  \href {https://doi.org/10.14722/ndss.2022.24285}
  {\path{doi:10.14722/ndss.2022.24285}}.

\bibitem{philippines2022osaec}
{Republic of the Philippines}.
\newblock {Republic Act No.} 11930: Anti-online sexual abuse or exploitation of
  children and anti-child sexual abuse or exploitation materials act, 2022.
\newblock See Section 35, Age Verification Protocols.
\newblock URL:
  \url{https://elibrary.judiciary.gov.ph/thebookshelf/showdocs/2/95572}.

\bibitem{silva2006log}
J.~M.~C. Santos~Silva and Silvana Tenreyro.
\newblock The log of gravity.
\newblock {\em The Review of Economics and Statistics}, 88(4):641--658, 2006.
\newblock \href {https://doi.org/10.1162/rest.88.4.641}
  {\path{doi:10.1162/rest.88.4.641}}.

\bibitem{scoblionkov_net_1998}
Deborah Scoblionkov.
\newblock Net {Porn} {Bill} {Far} {From} {Resolved}.
\newblock {\em Wired}, September 1998.
\newblock URL:
  \url{https://www.wired.com/1998/09/net-porn-bill-far-from-resolved/}.

\bibitem{singh2026roadsleadromevpn}
Sachin~Kumar Singh, Robert Ricci, and Alexander Gamero-Garrido.
\newblock Not all roads lead to {Rome}: How {VPN} selection alters what we
  measure and infer about web infrastructure, 2026.
\newblock URL: \url{https://arxiv.org/abs/2605.30692}, \href
  {https://arxiv.org/abs/2605.30692} {\path{arXiv:2605.30692}}.

\bibitem{soska2015marketplaces}
Kyle Soska and Nicolas Christin.
\newblock Measuring the longitudinal evolution of the online anonymous
  marketplace ecosystem.
\newblock In {\em 24th USENIX Security Symposium (USENIX Security 15)}, pages
  33--48. USENIX Association, 2015.
\newblock URL:
  \url{https://www.usenix.org/conference/usenixsecurity15/technical-sessions/presentation/soska}.

\bibitem{spencer2025ageverification}
Noah Spencer.
\newblock Age verification laws, firm responses, and porn consumption.
\newblock SSRN Working Paper, 2025.
\newblock \href {https://doi.org/10.2139/ssrn.5165280}
  {\path{doi:10.2139/ssrn.5165280}}.

\bibitem{statcounter2026usmobileos}
{StatCounter}.
\newblock Mobile operating system market share {United States of America}, July
  2026.
\newblock URL:
  \url{https://gs.statcounter.com/os-market-share/mobile/united-states-of-america}.

\bibitem{sc-paxton}
{Supreme Court of the United States}.
\newblock {Free Speech Coalition, Inc. v. Paxton}.
\newblock \url{https://www.supremecourt.gov/opinions/24pdf/23-1122_3e04.pdf},
  2025.

\bibitem{oxylabs-ethics}
Jurgita Tuzikaite.
\newblock Residential proxy acquisition: Best practices.
\newblock Oxylabs, September 2020.
\newblock Updated September 24, 2020.
\newblock URL: \url{https://oxylabs.io/blog/proxy-acquisition-best-practices}.

\bibitem{osa2023s230}
{UK Parliament}.
\newblock {Online Safety Act} 2023, section 230: ``age verification'' and ``age
  estimation'', 2023.
\newblock URL: \url{https://www.legislation.gov.uk/ukpga/2023/50/section/230}.

\bibitem{vallina2019tales}
Pelayo Vallina, \'{A}lvaro Feal, Julien Gamba, Narseo Vallina-Rodriguez, and
  Antonio~Fern\'{a}ndez Anta.
\newblock Tales from the porn: A comprehensive privacy analysis of the web porn
  ecosystem.
\newblock In {\em Proceedings of the Internet Measurement Conference}, IMC,
  page 245–258, New York, NY, USA, 2019. Association for Computing Machinery.
\newblock \href {https://doi.org/10.1145/3355369.3355583}
  {\path{doi:10.1145/3355369.3355583}}.

\bibitem{vu2024noeasywayout}
Anh~V. Vu, Alice Hutchings, and Ross Anderson.
\newblock No easy way out: The effectiveness of deplatforming an extremist
  forum to suppress hate and harassment.
\newblock In {\em 2024 IEEE Symposium on Security and Privacy}, pages 717--734,
  2024.
\newblock URL: \url{https://ieeexplore.ieee.org/document/10646800/}, \href
  {https://doi.org/10.1109/SP54263.2024.00007}
  {\path{doi:10.1109/SP54263.2024.00007}}.

\bibitem{way2026landscape}
Bailey Way, Joshua Grubbs, and Shane Kraus.
\newblock The landscape of pornography use by men in the {United States}.
\newblock Technical report, American Institute for Boys and Men, 2026.
\newblock \href {https://doi.org/10.13140/RG.2.2.33987.98081}
  {\path{doi:10.13140/RG.2.2.33987.98081}}.

\bibitem{wing2024stacked}
Coady Wing, Seth~M Freedman, and Alex Hollingsworth.
\newblock Stacked difference-in-differences.
\newblock Technical Report 32054, National Bureau of Economic Research, 2024.
\newblock \href {https://doi.org/10.3386/w32054} {\path{doi:10.3386/w32054}}.

\bibitem{woodley2025australian}
Giselle Woodley, Harrison~W See, Brian O'Neill, Lelia Green, Elisabeth
  Staksrud, and Paul Haskell-Dowland.
\newblock Australian teen voices on age verification and age assurance
  measures.
\newblock {\em Policy \& Internet}, 2025.
\newblock \href {https://doi.org/10.1002/poi3.70019}
  {\path{doi:10.1002/poi3.70019}}.

\bibitem{wright2025attitudes}
Paul~J Wright and Debby Herbenick.
\newblock Attitudes toward age-verification among {US} adults, adolescents, and
  parents.
\newblock {\em Journal of Sex \& Marital Therapy}, 51(2):219--223, 2025.
\newblock \href {https://doi.org/10.1080/0092623X.2025.2457436}
  {\path{doi:10.1080/0092623X.2025.2457436}}.

\bibitem{yao2025easy}
Yifan Yao, Shawn McCollum, Zhibo Sun, and Yue Zhang.
\newblock Easy as child's play: An empirical study on age verification of
  adult-oriented {Android} apps.
\newblock In {\em 34th USENIX Security Symposium (USENIX Security 25)}, pages
  21--39. USENIX Association, 2025.
\newblock URL:
  \url{https://www.usenix.org/conference/usenixsecurity25/presentation/yao-yifan}.

\bibitem{zeng2022internet}
Helen~Shuxuan Zeng, Brett Danaher, and Michael~D Smith.
\newblock Internet governance through site shutdowns: The impact of shutting
  down two major commercial sex advertising sites.
\newblock {\em Management Science}, 68(11):8234--8248, 2022.
\newblock \href {https://doi.org/10.1287/mnsc.2022.4498}
  {\path{doi:10.1287/mnsc.2022.4498}}.

\end{thebibliography}
\appendix
\renewcommand{\thetable}{S\arabic{table}}
\setcounter{table}{0}
\renewcommand{\thefigure}{S\arabic{figure}}
\setcounter{figure}{0}
\renewcommand{\theequation}{S\arabic{equation}}
\setcounter{equation}{0}

\begin{figure}[!ht] %
    \centering
    \includegraphics[width=\linewidth]{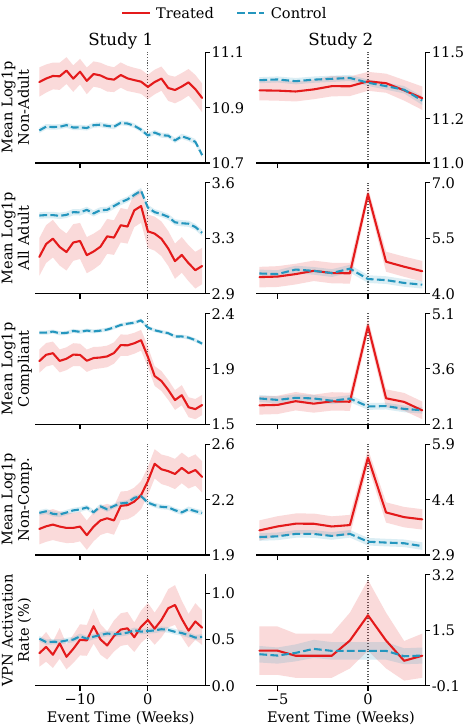}
    \caption{Observations of non-adult content consumption, adult content consumption---including non-/compliant---, and VPN activation rate for treated and control groups across studies and centered around event time. Outcomes are averaged across weeks and, where indicated, presented under \texttt{log1p} transformation.}
    \label{fig:trajectories}
\end{figure}

\section{Implementation details}
\label{app:impl}

This appendix gives the exact configuration, provider signatures, and pattern inventories summarized in \S\ref{sec:methodology}.

\subsection{Crawler configuration}
\label{app:config}
Table~\ref{tab:config} lists the exact browser, identity, and network settings the crawler applies on every visit, all held fixed across states so that only the vantage point varies.

\begin{table}[h]
\centering\small
\begin{tabular}{@{}ll@{}}
\toprule
Component & Setting \\
\midrule
Browser   & Playwright 1.57 on headless Chromium \\
Stealth   & \texttt{playwright-stealth} 2.0.3; automation flags off \\
Identity  & Chrome 136 UA; $1920\times1080$; \texttt{en-US} \\
Geo       & timezone and geolocation set per state \\
Resources & images/fonts on; media, ad, tracking hosts off \\
Context   & fresh per visit (no shared cookies/cache/storage) \\
Timeouts  & 30\,s navigation; 120\,s hard cap per visit \\
Retries   & one, on a transient network or proxy error \\
Proxy     & Oxylabs residential; rotating state exit \\
\bottomrule
\end{tabular}
\caption{Crawler configuration (\S\ref{sec:crawler}).}
\label{tab:config}
\end{table}

\subsection{Terminology}
\label{apx:terminology}
US laws use ``age verification'' broadly, and we follow that usage. The UK regulator Ofcom draws finer distinctions~\cite{ofcom2025heaa,osa2023s230}: \emph{age verification} aims to verify a user's exact age (e.g., by matching a photo ID), \emph{age estimation} estimates an age or age range (e.g., from a facial image), and \emph{age assurance} covers both. Our \tid{} category corresponds to age assurance in Ofcom's terms. Our \tclick{} category corresponds to self-declaration, which Ofcom does not consider age assurance. Geo-blocks and account walls fall outside these terms: the former deny access regardless of age, and the latter may or may not include age assurance.

\subsection{Age-verification providers}
\label{app:providers}
The classifier fingerprints $41$ named providers through four channels: script
and asset URLs, DOM class/\texttt{id}/data attributes, network requests to
provider API domains, and verification iframes (\S\ref{sec:classifier}).
We built the provider list from vendors we encountered while crawling and from
well-known age- and identity-verification services, writing each provider's
patterns from its live deployments and public documentation. The providers are:
Yoti, Veriff, Jumio, Onfido, AgeChecker.Net, Shufti Pro, IDnow, Trulioo, AU10TIX, Persona, Veratad, Civic, AgeID, LA Wallet, VerifyMy.Age, AgeChecked, Privately SA, Aristotle Integrity, FaceTec, Ondato, iDenfy, Sumsub, GeoComply, Checkout Age Verification, BlueCheck, Dutchie, Jane Technologies, HyperVerge, Incode, Daon, AuthenticID, Token of Trust, PRIVO, k-ID, Microblink, AgeVerify, Age Gate (WordPress), VerifyMy, Didit, AgeGo, and PumpVerify.

\subsection{Signal and interaction patterns}
\label{app:patterns}

We built these pattern sets iteratively: we seeded each from known providers, common age-gate wording, and standard block and withdrawal language, then expanded and corrected them against the pages we crawled. They are inputs to the classifier (\S\ref{sec:classifier}, Algorithm~\ref{alg:classify}): no single pattern sets a label, and a match counts only once the bounded interaction confirms that a barrier withholds content. A suppression list of responsibility disclaimers, legal boilerplate, and generic entry text prevents over-matching. The sets are:

\begin{itemize}
\item \textbf{Keywords:} 50 high- and 43 medium-confidence weighted phrases (e.g.\ ``verify your age'', ``government-issued ID''); matches accumulate weighted evidence toward an age gate but never decide a label alone.
\item \textbf{Providers:} client-side markers (e.g.\ \texttt{yoti-sdk}, \texttt{data-yoti}) and $\sim$20 API domains (e.g.\ \texttt{api.yoti.com}), matched on a provider's own markup as described in \S\ref{sec:classifier}.
\item \textbf{Forms:} age or identity inputs, namely a date-of-birth field, an ID or document file upload, or a face or liveness capture element.
\item \textbf{Geo-block:} unavailability or VPN phrasing that co-occurs with a blocking cue (``not available'', ``blocked'', ``restricted''), state statute citations (H.B.~1181, Act~440, S.B.~287, \ldots), or an off-domain redirect to a known withdrawal host.
\item \textbf{Gate detection:} $\sim$530 selectors for modals, overlays, and disclaimers, plus a rule that treats a page with almost no content (few links or thumbnails) as a gate rather than open content, since open adult pages are otherwise content-dense.
\item \textbf{Content tiles:} 25 selectors (generic \texttt{/video/}, \texttt{/watch/} links plus per-site grids), used to surface a gate during the interaction.
\end{itemize}

\subsection{Classification algorithm}
\label{app:algorithm}
Algorithm~\ref{alg:classify} states the full rule the classifier applies to each (site, state) pair: the pre-classification guards, the bounded interaction, and the ordered cascade.
\begin{algorithm*}[t]
\caption{Classification of one (site, state) pair: site $s$ viewed from state $v$. The classifier
assigns the strongest restriction the visitor encounters: a geo-block is a location barrier on its
own, and the remaining labels form a verification ladder, \tid{} $>$ \taccount{} $>$ \tclick{}.
Interaction is depth-1: the crawler reverts any click that navigates off-page.}
\label{alg:classify}
\small
\begin{algorithmic}[1]
\Require entry URL $u$; proxy exit node $e$ for state $v$; browser timezone and geolocation set to $v$
\State apply stealth; $p \gets \textproc{Load}(u,e)$; dismiss cookie consent

\Statex \textit{Pre-classification guards --- each returns at once, recording an error type}
\If{$\textproc{BotChallenge}(p)$} \State \Return \textsc{fail} \EndIf
\If{$\textproc{NetError}(p) \lor \textproc{SilentCapture}(p) \lor (\textproc{HttpError}(p) \land \lnot\,\textproc{GeoText}(p))$}
  \State \Return \textsc{fail} \Comment{connection / capture / HTTP 429, 5xx, 403 without a withdrawal body}
\EndIf
\If{$\textproc{CrossDomainRedirect}(p)$ persists after one retry}
  \State \Return \tgeo{} \textbf{if} the target is a known withdrawal host, \tid{} \textbf{if} a known verification-provider host, \textbf{else} \textsc{fail} (ad-redirect)
\EndIf

\Statex \textit{Gate discovery and bounded interaction}
\State $g \gets \textproc{FindGate}(p)$ \Comment{existing popup, overlay, iframe, hidden modal, or data-attribute}
\If{$g = \emptyset \land \lnot\,\textproc{ContentVisible}(p)$}
  \State $g \gets \textproc{ClickContentTiles}(p)$ \Comment{click content tiles, reverting on navigation, until a gate surfaces}
\EndIf
\State $\sigma \gets \textproc{Signals}(p)$ \Comment{provider fingerprints, form fields, geo/withdrawal text; also a safe-for-work lock, recorded but not a label}

\Statex \textit{Assign the strongest restriction present}
\If{$\textproc{GeoText}(p)$ withholds content \textbf{and} no active age or identity check is present}
  \State \Return \tgeo{} \Comment{location barrier}
\ElsIf{$\sigma$ or $g$ exposes an active age or identity check}
  \State \Return \tid{} \Comment{strongest signal: a verifier or verification form, on the page or behind the gate; a birthdate field in a registration form is not an \tid{} signal}
\ElsIf{$\textproc{LoginWall}(p,g)$ withholds content}
  \State \Return \taccount{} \Comment{a login, registration, or subscription wall}
\ElsIf{$g \neq \emptyset \land \textproc{SingleAffirmationOpens}(g)$}
  \State \Return \tclick{} \Comment{weakest signal: one-click self-attestation}
\Else
  \State \Return \tnone{}
\EndIf
\end{algorithmic}
\end{algorithm*}

\subsection{Datacenter vs. Residential Proxies}
\label{apx:datacenter-test}

Prior work shows that network vantage points can affect web measurement results, particularly when comparing cloud and residential networks~\cite{jueckstock2021towards,mcdonald2018403}. We therefore tested whether a commercial datacenter proxy network could support our per-state measurements.

First, datacenter exits were not reliably geolocated to the requested state. Across 150 requests, three per state and each checked with \texttt{ipinfo.io}, only 42\% (63/150) resolved to the requested state. Twenty-two states never produced a correctly geolocated exit, and only 7 of the 24 states with age-verification laws were reliable.
Second, even correctly geolocated datacenter exits did not reliably reproduce the residential measurement. We rescanned 35 Texas sites using datacenter exits verified to be in Texas and compared them with a residential Texas vantage point. Two sites failed to return a result, leaving 33 comparable sites, of which only 42\% (14/33) received the same label; four of the disagreements were sites that blocked the datacenter IP outright.

Residential proxies avoided both problems: all 150 requests resolved to the requested state (150/150), while providing vantage points from end-user networks. We therefore conduct our measurements exclusively from residential proxies. We discuss the associated ethical considerations in the~\nameref{sec:ethics} section.

\subsection{Per-state compliance outcomes}
\label{app:per-state}
Table~\ref{tab:per-state} reports, for each state, the share of sites showing each compliance mechanism.
\begin{table*}[p]
\centering
\small
\begin{tabular}{lrrrrrrr}
\toprule
State & $N$ & \tid{} & \tgeo{} & \taccount{} & \tclick{} & \tnone{} & Compl.\% \\
\midrule
\rowcolor{gray!12}\multicolumn{8}{l}{\textit{States with an AV law}} \\
\midrule
AL & 840 & \gradcelltext{7.1}{0}{100}{white}{orange}{100}{60 (7.1)} & \gradcelltext{8.0}{0}{100}{white}{orange}{100}{67 (8.0)} & \gradcelltext{14.9}{0}{100}{white}{orange}{100}{125 (14.9)} & \gradcelltext{9.6}{0}{100}{white}{orange}{100}{81 (9.6)} & \gradcelltext{60.1}{0}{100}{white}{orange}{100}{505 (60.1)} & \gradcell{30.0}{25}{33}{red}{green}{50}30.0 \\
AR & 839 & \gradcelltext{8.2}{0}{100}{white}{orange}{100}{69 (8.2)} & \gradcelltext{6.6}{0}{100}{white}{orange}{100}{55 (6.6)} & \gradcelltext{15.7}{0}{100}{white}{orange}{100}{132 (15.7)} & \gradcelltext{10.7}{0}{100}{white}{orange}{100}{90 (10.7)} & \gradcelltext{58.5}{0}{100}{white}{orange}{100}{491 (58.5)} & \gradcell{30.5}{25}{33}{red}{green}{50}30.5 \\
AZ & 845 & \gradcelltext{7.6}{0}{100}{white}{orange}{100}{64 (7.6)} & \gradcelltext{4.9}{0}{100}{white}{orange}{100}{41 (4.9)} & \gradcelltext{16.8}{0}{100}{white}{orange}{100}{142 (16.8)} & \gradcelltext{10.3}{0}{100}{white}{orange}{100}{87 (10.3)} & \gradcelltext{60.2}{0}{100}{white}{orange}{100}{509 (60.2)} & \gradcell{29.2}{25}{33}{red}{green}{50}29.2 \\
FL & 849 & \gradcelltext{9.0}{0}{100}{white}{orange}{100}{76 (9.0)} & \gradcelltext{5.4}{0}{100}{white}{orange}{100}{46 (5.4)} & \gradcelltext{16.7}{0}{100}{white}{orange}{100}{142 (16.7)} & \gradcelltext{9.8}{0}{100}{white}{orange}{100}{83 (9.8)} & \gradcelltext{58.9}{0}{100}{white}{orange}{100}{500 (58.9)} & \gradcell{31.1}{25}{33}{red}{green}{50}31.1 \\
GA & 845 & \gradcelltext{7.7}{0}{100}{white}{orange}{100}{65 (7.7)} & \gradcelltext{6.2}{0}{100}{white}{orange}{100}{52 (6.2)} & \gradcelltext{15.9}{0}{100}{white}{orange}{100}{134 (15.9)} & \gradcelltext{9.9}{0}{100}{white}{orange}{100}{84 (9.9)} & \gradcelltext{60.1}{0}{100}{white}{orange}{100}{508 (60.1)} & \gradcell{29.7}{25}{33}{red}{green}{50}29.7 \\
ID & 845 & \gradcelltext{7.9}{0}{100}{white}{orange}{100}{67 (7.9)} & \gradcelltext{5.1}{0}{100}{white}{orange}{100}{43 (5.1)} & \gradcelltext{16.8}{0}{100}{white}{orange}{100}{142 (16.8)} & \gradcelltext{10.3}{0}{100}{white}{orange}{100}{87 (10.3)} & \gradcelltext{59.5}{0}{100}{white}{orange}{100}{503 (59.5)} & \gradcell{29.8}{25}{33}{red}{green}{50}29.8 \\
IN & 845 & \gradcelltext{7.8}{0}{100}{white}{orange}{100}{66 (7.8)} & \gradcelltext{5.2}{0}{100}{white}{orange}{100}{44 (5.2)} & \gradcelltext{16.9}{0}{100}{white}{orange}{100}{143 (16.9)} & \gradcelltext{10.5}{0}{100}{white}{orange}{100}{89 (10.5)} & \gradcelltext{59.3}{0}{100}{white}{orange}{100}{501 (59.3)} & \gradcell{29.9}{25}{33}{red}{green}{50}29.9 \\
KS & 838 & \gradcelltext{8.9}{0}{100}{white}{orange}{100}{75 (8.9)} & \gradcelltext{6.1}{0}{100}{white}{orange}{100}{51 (6.1)} & \gradcelltext{16.8}{0}{100}{white}{orange}{100}{141 (16.8)} & \gradcelltext{9.9}{0}{100}{white}{orange}{100}{83 (9.9)} & \gradcelltext{58.0}{0}{100}{white}{orange}{100}{486 (58.0)} & \gradcell{31.9}{25}{33}{red}{green}{50}31.9 \\
KY & 845 & \gradcelltext{7.7}{0}{100}{white}{orange}{100}{65 (7.7)} & \gradcelltext{5.1}{0}{100}{white}{orange}{100}{43 (5.1)} & \gradcelltext{16.7}{0}{100}{white}{orange}{100}{141 (16.7)} & \gradcelltext{10.4}{0}{100}{white}{orange}{100}{88 (10.4)} & \gradcelltext{59.9}{0}{100}{white}{orange}{100}{506 (59.9)} & \gradcell{29.5}{25}{33}{red}{green}{50}29.5 \\
LA & 846 & \gradcelltext{9.1}{0}{100}{white}{orange}{100}{77 (9.1)} & \gradcelltext{4.1}{0}{100}{white}{orange}{100}{35 (4.1)} & \gradcelltext{16.5}{0}{100}{white}{orange}{100}{140 (16.5)} & \gradcelltext{10.4}{0}{100}{white}{orange}{100}{88 (10.4)} & \gradcelltext{59.6}{0}{100}{white}{orange}{100}{504 (59.6)} & \gradcell{29.8}{25}{33}{red}{green}{50}29.8 \\
MO & 846 & \gradcelltext{6.4}{0}{100}{white}{orange}{100}{54 (6.4)} & \gradcelltext{5.1}{0}{100}{white}{orange}{100}{43 (5.1)} & \gradcelltext{16.3}{0}{100}{white}{orange}{100}{138 (16.3)} & \gradcelltext{9.9}{0}{100}{white}{orange}{100}{84 (9.9)} & \gradcelltext{62.1}{0}{100}{white}{orange}{100}{525 (62.1)} & \gradcell{27.8}{25}{33}{red}{green}{50}27.8 \\
MS & 844 & \gradcelltext{7.9}{0}{100}{white}{orange}{100}{67 (7.9)} & \gradcelltext{6.5}{0}{100}{white}{orange}{100}{55 (6.5)} & \gradcelltext{15.6}{0}{100}{white}{orange}{100}{132 (15.6)} & \gradcelltext{10.5}{0}{100}{white}{orange}{100}{89 (10.5)} & \gradcelltext{59.0}{0}{100}{white}{orange}{100}{498 (59.0)} & \gradcell{30.1}{25}{33}{red}{green}{50}30.1 \\
MT & 844 & \gradcelltext{7.3}{0}{100}{white}{orange}{100}{62 (7.3)} & \gradcelltext{4.7}{0}{100}{white}{orange}{100}{40 (4.7)} & \gradcelltext{16.9}{0}{100}{white}{orange}{100}{143 (16.9)} & \gradcelltext{10.2}{0}{100}{white}{orange}{100}{86 (10.2)} & \gradcelltext{60.4}{0}{100}{white}{orange}{100}{510 (60.4)} & \gradcell{29.0}{25}{33}{red}{green}{50}29.0 \\
NC & 839 & \gradcelltext{7.6}{0}{100}{white}{orange}{100}{64 (7.6)} & \gradcelltext{5.7}{0}{100}{white}{orange}{100}{48 (5.7)} & \gradcelltext{16.4}{0}{100}{white}{orange}{100}{138 (16.4)} & \gradcelltext{10.1}{0}{100}{white}{orange}{100}{85 (10.1)} & \gradcelltext{59.7}{0}{100}{white}{orange}{100}{501 (59.7)} & \gradcell{29.8}{25}{33}{red}{green}{50}29.8 \\
ND & 845 & \gradcelltext{7.5}{0}{100}{white}{orange}{100}{63 (7.5)} & \gradcelltext{5.1}{0}{100}{white}{orange}{100}{43 (5.1)} & \gradcelltext{16.7}{0}{100}{white}{orange}{100}{141 (16.7)} & \gradcelltext{10.1}{0}{100}{white}{orange}{100}{85 (10.1)} & \gradcelltext{60.5}{0}{100}{white}{orange}{100}{511 (60.5)} & \gradcell{29.2}{25}{33}{red}{green}{50}29.2 \\
NE & 844 & \gradcelltext{7.0}{0}{100}{white}{orange}{100}{59 (7.0)} & \gradcelltext{5.0}{0}{100}{white}{orange}{100}{42 (5.0)} & \gradcelltext{16.8}{0}{100}{white}{orange}{100}{142 (16.8)} & \gradcelltext{10.4}{0}{100}{white}{orange}{100}{88 (10.4)} & \gradcelltext{60.5}{0}{100}{white}{orange}{100}{511 (60.5)} & \gradcell{28.8}{25}{33}{red}{green}{50}28.8 \\
OH & 841 & \gradcelltext{5.9}{0}{100}{white}{orange}{100}{50 (5.9)} & \gradcelltext{3.7}{0}{100}{white}{orange}{100}{31 (3.7)} & \gradcelltext{16.8}{0}{100}{white}{orange}{100}{141 (16.8)} & \gradcelltext{10.5}{0}{100}{white}{orange}{100}{88 (10.5)} & \gradcelltext{62.9}{0}{100}{white}{orange}{100}{529 (62.9)} & \gradcell{26.4}{25}{33}{red}{green}{50}26.4 \\
OK & 842 & \gradcelltext{8.2}{0}{100}{white}{orange}{100}{69 (8.2)} & \gradcelltext{5.3}{0}{100}{white}{orange}{100}{45 (5.3)} & \gradcelltext{16.7}{0}{100}{white}{orange}{100}{141 (16.7)} & \gradcelltext{10.5}{0}{100}{white}{orange}{100}{88 (10.5)} & \gradcelltext{59.0}{0}{100}{white}{orange}{100}{497 (59.0)} & \gradcell{30.3}{25}{33}{red}{green}{50}30.3 \\
SC & 845 & \gradcelltext{8.5}{0}{100}{white}{orange}{100}{72 (8.5)} & \gradcelltext{5.3}{0}{100}{white}{orange}{100}{45 (5.3)} & \gradcelltext{16.4}{0}{100}{white}{orange}{100}{139 (16.4)} & \gradcelltext{10.3}{0}{100}{white}{orange}{100}{87 (10.3)} & \gradcelltext{59.2}{0}{100}{white}{orange}{100}{500 (59.2)} & \gradcell{30.3}{25}{33}{red}{green}{50}30.3 \\
SD & 842 & \gradcelltext{7.6}{0}{100}{white}{orange}{100}{64 (7.6)} & \gradcelltext{5.5}{0}{100}{white}{orange}{100}{46 (5.5)} & \gradcelltext{16.7}{0}{100}{white}{orange}{100}{141 (16.7)} & \gradcelltext{10.3}{0}{100}{white}{orange}{100}{87 (10.3)} & \gradcelltext{59.6}{0}{100}{white}{orange}{100}{502 (59.6)} & \gradcell{29.8}{25}{33}{red}{green}{50}29.8 \\
TN & 842 & \gradcelltext{9.1}{0}{100}{white}{orange}{100}{77 (9.1)} & \gradcelltext{7.1}{0}{100}{white}{orange}{100}{60 (7.1)} & \gradcelltext{15.2}{0}{100}{white}{orange}{100}{128 (15.2)} & \gradcelltext{9.0}{0}{100}{white}{orange}{100}{76 (9.0)} & \gradcelltext{59.1}{0}{100}{white}{orange}{100}{498 (59.1)} & \gradcell{31.5}{25}{33}{red}{green}{50}31.5 \\
TX & 838 & \gradcelltext{8.2}{0}{100}{white}{orange}{100}{69 (8.2)} & \gradcelltext{5.5}{0}{100}{white}{orange}{100}{46 (5.5)} & \gradcelltext{16.8}{0}{100}{white}{orange}{100}{141 (16.8)} & \gradcelltext{10.4}{0}{100}{white}{orange}{100}{87 (10.4)} & \gradcelltext{58.8}{0}{100}{white}{orange}{100}{493 (58.8)} & \gradcell{30.5}{25}{33}{red}{green}{50}30.5 \\
UT & 840 & \gradcelltext{8.0}{0}{100}{white}{orange}{100}{67 (8.0)} & \gradcelltext{5.8}{0}{100}{white}{orange}{100}{49 (5.8)} & \gradcelltext{17.0}{0}{100}{white}{orange}{100}{143 (17.0)} & \gradcelltext{10.8}{0}{100}{white}{orange}{100}{91 (10.8)} & \gradcelltext{58.1}{0}{100}{white}{orange}{100}{488 (58.1)} & \gradcell{30.8}{25}{33}{red}{green}{50}30.8 \\
VA & 837 & \gradcelltext{8.1}{0}{100}{white}{orange}{100}{68 (8.1)} & \gradcelltext{5.6}{0}{100}{white}{orange}{100}{47 (5.6)} & \gradcelltext{17.0}{0}{100}{white}{orange}{100}{142 (17.0)} & \gradcelltext{10.2}{0}{100}{white}{orange}{100}{85 (10.2)} & \gradcelltext{58.9}{0}{100}{white}{orange}{100}{493 (58.9)} & \gradcell{30.7}{25}{33}{red}{green}{50}30.7 \\
WY & 843 & \gradcelltext{7.8}{0}{100}{white}{orange}{100}{66 (7.8)} & \gradcelltext{5.1}{0}{100}{white}{orange}{100}{43 (5.1)} & \gradcelltext{16.7}{0}{100}{white}{orange}{100}{141 (16.7)} & \gradcelltext{10.2}{0}{100}{white}{orange}{100}{86 (10.2)} & \gradcelltext{59.8}{0}{100}{white}{orange}{100}{504 (59.8)} & \gradcell{29.7}{25}{33}{red}{green}{50}29.7 \\
\midrule
\rowcolor{gray!12}\multicolumn{8}{l}{\textit{States without an AV law}} \\
\midrule
AK & 849 & \gradcelltext{0.0}{0}{100}{white}{orange}{100}{0 (0.0)} & \gradcelltext{0.1}{0}{100}{white}{orange}{100}{1 (0.1)} & \gradcelltext{11.4}{0}{100}{white}{orange}{100}{97 (11.4)} & \gradcelltext{22.4}{0}{100}{white}{orange}{100}{190 (22.4)} & \gradcelltext{65.8}{0}{100}{white}{orange}{100}{559 (65.8)} & -- \\
CA & 846 & \gradcelltext{0.1}{0}{100}{white}{orange}{100}{1 (0.1)} & \gradcelltext{0.2}{0}{100}{white}{orange}{100}{2 (0.2)} & \gradcelltext{11.2}{0}{100}{white}{orange}{100}{95 (11.2)} & \gradcelltext{22.5}{0}{100}{white}{orange}{100}{190 (22.5)} & \gradcelltext{65.6}{0}{100}{white}{orange}{100}{555 (65.6)} & -- \\
CO & 845 & \gradcelltext{0.4}{0}{100}{white}{orange}{100}{3 (0.4)} & \gradcelltext{0.2}{0}{100}{white}{orange}{100}{2 (0.2)} & \gradcelltext{11.5}{0}{100}{white}{orange}{100}{97 (11.5)} & \gradcelltext{22.0}{0}{100}{white}{orange}{100}{186 (22.0)} & \gradcelltext{65.7}{0}{100}{white}{orange}{100}{555 (65.7)} & -- \\
CT & 847 & \gradcelltext{0.0}{0}{100}{white}{orange}{100}{0 (0.0)} & \gradcelltext{0.1}{0}{100}{white}{orange}{100}{1 (0.1)} & \gradcelltext{11.5}{0}{100}{white}{orange}{100}{97 (11.5)} & \gradcelltext{22.4}{0}{100}{white}{orange}{100}{190 (22.4)} & \gradcelltext{65.8}{0}{100}{white}{orange}{100}{557 (65.8)} & -- \\
DE & 847 & \gradcelltext{0.1}{0}{100}{white}{orange}{100}{1 (0.1)} & \gradcelltext{0.1}{0}{100}{white}{orange}{100}{1 (0.1)} & \gradcelltext{11.6}{0}{100}{white}{orange}{100}{98 (11.6)} & \gradcelltext{22.0}{0}{100}{white}{orange}{100}{186 (22.0)} & \gradcelltext{66.0}{0}{100}{white}{orange}{100}{559 (66.0)} & -- \\
HI & 839 & \gradcelltext{0.1}{0}{100}{white}{orange}{100}{1 (0.1)} & \gradcelltext{0.1}{0}{100}{white}{orange}{100}{1 (0.1)} & \gradcelltext{11.6}{0}{100}{white}{orange}{100}{97 (11.6)} & \gradcelltext{22.2}{0}{100}{white}{orange}{100}{186 (22.2)} & \gradcelltext{65.8}{0}{100}{white}{orange}{100}{552 (65.8)} & -- \\
IA & 842 & \gradcelltext{0.4}{0}{100}{white}{orange}{100}{3 (0.4)} & \gradcelltext{0.2}{0}{100}{white}{orange}{100}{2 (0.2)} & \gradcelltext{11.5}{0}{100}{white}{orange}{100}{97 (11.5)} & \gradcelltext{22.1}{0}{100}{white}{orange}{100}{186 (22.1)} & \gradcelltext{65.6}{0}{100}{white}{orange}{100}{552 (65.6)} & -- \\
IL & 849 & \gradcelltext{0.1}{0}{100}{white}{orange}{100}{1 (0.1)} & \gradcelltext{0.2}{0}{100}{white}{orange}{100}{2 (0.2)} & \gradcelltext{11.4}{0}{100}{white}{orange}{100}{97 (11.4)} & \gradcelltext{22.4}{0}{100}{white}{orange}{100}{190 (22.4)} & \gradcelltext{65.6}{0}{100}{white}{orange}{100}{557 (65.6)} & -- \\
MA & 845 & \gradcelltext{0.0}{0}{100}{white}{orange}{100}{0 (0.0)} & \gradcelltext{0.1}{0}{100}{white}{orange}{100}{1 (0.1)} & \gradcelltext{11.5}{0}{100}{white}{orange}{100}{97 (11.5)} & \gradcelltext{22.2}{0}{100}{white}{orange}{100}{188 (22.2)} & \gradcelltext{65.9}{0}{100}{white}{orange}{100}{557 (65.9)} & -- \\
MD & 845 & \gradcelltext{0.1}{0}{100}{white}{orange}{100}{1 (0.1)} & \gradcelltext{0.4}{0}{100}{white}{orange}{100}{3 (0.4)} & \gradcelltext{11.5}{0}{100}{white}{orange}{100}{97 (11.5)} & \gradcelltext{21.8}{0}{100}{white}{orange}{100}{184 (21.8)} & \gradcelltext{66.0}{0}{100}{white}{orange}{100}{558 (66.0)} & -- \\
ME & 844 & \gradcelltext{0.0}{0}{100}{white}{orange}{100}{0 (0.0)} & \gradcelltext{0.1}{0}{100}{white}{orange}{100}{1 (0.1)} & \gradcelltext{11.3}{0}{100}{white}{orange}{100}{95 (11.3)} & \gradcelltext{22.6}{0}{100}{white}{orange}{100}{191 (22.6)} & \gradcelltext{65.8}{0}{100}{white}{orange}{100}{555 (65.8)} & -- \\
MI & 843 & \gradcelltext{0.0}{0}{100}{white}{orange}{100}{0 (0.0)} & \gradcelltext{0.1}{0}{100}{white}{orange}{100}{1 (0.1)} & \gradcelltext{11.5}{0}{100}{white}{orange}{100}{97 (11.5)} & \gradcelltext{22.1}{0}{100}{white}{orange}{100}{186 (22.1)} & \gradcelltext{66.1}{0}{100}{white}{orange}{100}{557 (66.1)} & -- \\
MN & 847 & \gradcelltext{0.2}{0}{100}{white}{orange}{100}{2 (0.2)} & \gradcelltext{0.1}{0}{100}{white}{orange}{100}{1 (0.1)} & \gradcelltext{11.5}{0}{100}{white}{orange}{100}{97 (11.5)} & \gradcelltext{22.1}{0}{100}{white}{orange}{100}{187 (22.1)} & \gradcelltext{65.9}{0}{100}{white}{orange}{100}{558 (65.9)} & -- \\
NH & 843 & \gradcelltext{0.1}{0}{100}{white}{orange}{100}{1 (0.1)} & \gradcelltext{0.1}{0}{100}{white}{orange}{100}{1 (0.1)} & \gradcelltext{11.4}{0}{100}{white}{orange}{100}{96 (11.4)} & \gradcelltext{22.4}{0}{100}{white}{orange}{100}{189 (22.4)} & \gradcelltext{65.7}{0}{100}{white}{orange}{100}{554 (65.7)} & -- \\
NJ & 845 & \gradcelltext{0.0}{0}{100}{white}{orange}{100}{0 (0.0)} & \gradcelltext{0.1}{0}{100}{white}{orange}{100}{1 (0.1)} & \gradcelltext{11.5}{0}{100}{white}{orange}{100}{97 (11.5)} & \gradcelltext{22.2}{0}{100}{white}{orange}{100}{188 (22.2)} & \gradcelltext{65.9}{0}{100}{white}{orange}{100}{557 (65.9)} & -- \\
NM & 844 & \gradcelltext{0.0}{0}{100}{white}{orange}{100}{0 (0.0)} & \gradcelltext{0.2}{0}{100}{white}{orange}{100}{2 (0.2)} & \gradcelltext{11.4}{0}{100}{white}{orange}{100}{96 (11.4)} & \gradcelltext{22.4}{0}{100}{white}{orange}{100}{189 (22.4)} & \gradcelltext{65.8}{0}{100}{white}{orange}{100}{555 (65.8)} & -- \\
NV & 845 & \gradcelltext{0.1}{0}{100}{white}{orange}{100}{1 (0.1)} & \gradcelltext{0.1}{0}{100}{white}{orange}{100}{1 (0.1)} & \gradcelltext{11.5}{0}{100}{white}{orange}{100}{97 (11.5)} & \gradcelltext{22.0}{0}{100}{white}{orange}{100}{186 (22.0)} & \gradcelltext{66.0}{0}{100}{white}{orange}{100}{558 (66.0)} & -- \\
NY & 848 & \gradcelltext{0.0}{0}{100}{white}{orange}{100}{0 (0.0)} & \gradcelltext{0.1}{0}{100}{white}{orange}{100}{1 (0.1)} & \gradcelltext{11.3}{0}{100}{white}{orange}{100}{96 (11.3)} & \gradcelltext{22.1}{0}{100}{white}{orange}{100}{187 (22.1)} & \gradcelltext{66.3}{0}{100}{white}{orange}{100}{562 (66.3)} & -- \\
OR & 844 & \gradcelltext{0.0}{0}{100}{white}{orange}{100}{0 (0.0)} & \gradcelltext{0.1}{0}{100}{white}{orange}{100}{1 (0.1)} & \gradcelltext{11.5}{0}{100}{white}{orange}{100}{97 (11.5)} & \gradcelltext{22.3}{0}{100}{white}{orange}{100}{188 (22.3)} & \gradcelltext{65.9}{0}{100}{white}{orange}{100}{556 (65.9)} & -- \\
PA & 847 & \gradcelltext{0.2}{0}{100}{white}{orange}{100}{2 (0.2)} & \gradcelltext{0.1}{0}{100}{white}{orange}{100}{1 (0.1)} & \gradcelltext{11.5}{0}{100}{white}{orange}{100}{97 (11.5)} & \gradcelltext{22.0}{0}{100}{white}{orange}{100}{186 (22.0)} & \gradcelltext{66.0}{0}{100}{white}{orange}{100}{559 (66.0)} & -- \\
RI & 846 & \gradcelltext{0.0}{0}{100}{white}{orange}{100}{0 (0.0)} & \gradcelltext{0.1}{0}{100}{white}{orange}{100}{1 (0.1)} & \gradcelltext{11.5}{0}{100}{white}{orange}{100}{97 (11.5)} & \gradcelltext{22.2}{0}{100}{white}{orange}{100}{188 (22.2)} & \gradcelltext{66.0}{0}{100}{white}{orange}{100}{558 (66.0)} & -- \\
VT & 844 & \gradcelltext{0.0}{0}{100}{white}{orange}{100}{0 (0.0)} & \gradcelltext{0.1}{0}{100}{white}{orange}{100}{1 (0.1)} & \gradcelltext{11.5}{0}{100}{white}{orange}{100}{97 (11.5)} & \gradcelltext{22.5}{0}{100}{white}{orange}{100}{190 (22.5)} & \gradcelltext{65.6}{0}{100}{white}{orange}{100}{554 (65.6)} & -- \\
WA & 845 & \gradcelltext{0.0}{0}{100}{white}{orange}{100}{0 (0.0)} & \gradcelltext{0.2}{0}{100}{white}{orange}{100}{2 (0.2)} & \gradcelltext{11.5}{0}{100}{white}{orange}{100}{97 (11.5)} & \gradcelltext{22.2}{0}{100}{white}{orange}{100}{188 (22.2)} & \gradcelltext{65.8}{0}{100}{white}{orange}{100}{556 (65.8)} & -- \\
WI & 845 & \gradcelltext{0.0}{0}{100}{white}{orange}{100}{0 (0.0)} & \gradcelltext{0.4}{0}{100}{white}{orange}{100}{3 (0.4)} & \gradcelltext{11.4}{0}{100}{white}{orange}{100}{96 (11.4)} & \gradcelltext{22.2}{0}{100}{white}{orange}{100}{188 (22.2)} & \gradcelltext{65.8}{0}{100}{white}{orange}{100}{556 (65.8)} & -- \\
WV & 846 & \gradcelltext{0.2}{0}{100}{white}{orange}{100}{2 (0.2)} & \gradcelltext{0.6}{0}{100}{white}{orange}{100}{5 (0.6)} & \gradcelltext{11.5}{0}{100}{white}{orange}{100}{97 (11.5)} & \gradcelltext{21.6}{0}{100}{white}{orange}{100}{183 (21.6)} & \gradcelltext{65.8}{0}{100}{white}{orange}{100}{557 (65.8)} & -- \\
\bottomrule
\end{tabular}
\caption{Per-state compliance outcomes across all 50 states, grouped by AV law status as of EOY 2025. $N$ is the number of sites we successfully labeled from that state (out of 948). Percentages are computed row-wise, for each $N$. Compliance is undefined for states without an AV law and is marked ``--''. Columns may sum to slightly less than $N$ because of a few off-domain redirects.}
\label{tab:per-state}
\end{table*}

\subsection{Per-label validation}
\label{app:confusion}
Table~\ref{tab:confusion} gives the full confusion matrix behind the validation agreement in \S\ref{sec:validation}, over the $4{,}250$ characterized (site, state) cells. Disagreements are almost entirely under-calls: an enforcing gate read as \tnone{} (76 self-attestations, 21 identity checks, and 3 geo-blocks, the 100 false negatives) or as a weaker rung (27 account walls and 25 identity checks read as \tclick{}). Identity verification is the hardest label, at $73.3\%$ recall, because a real check often sits behind a gate the crawler resolves only as far as the weaker self-attestation; \tnone{}, \taccount{}, and \tgeo{} each exceed $95\%$.
\begin{table}[t]
\centering
\resizebox{\columnwidth}{!}{%
\begin{tabular}{@{}lrrrrr@{}}
\toprule
 & \multicolumn{5}{c}{\textit{Classifier label}} \\
\cmidrule(l){2-6}
\textit{Manual label} & None & Self-att. & Account & Age verif. & Geo-block \\
\midrule
\tnone{}          & 2701 & 15  & 0   & 0   & 0   \\
\tclick{}         & 76   & 461 & 0   & 0   & 0   \\
\taccount{}       & 0    & 27  & 690 & 0   & 0   \\
\tid{}            & 21   & 25  & 0   & 126 & 0   \\
\tgeo{}           & 3    & 0   & 1   & 1   & 103 \\
\bottomrule
\end{tabular}%
}
\caption{Confusion matrix over the $4{,}250$ fully characterized validation
cells (rows: manual ground truth; columns: classifier label). The diagonal
holds $4{,}081$ agreements; counting the $100$ cells from two unscorable sites
as errors gives the $93.8\%$ ($4{,}081/4{,}350$) agreement reported in
Section~\ref{sec:validation}. Per-label recall: \tnone{} 99.4\%, \tclick{}
85.8\%, \taccount{} 96.2\%, \tid{} 73.3\%, \tgeo{} 95.4\%.}
\label{tab:confusion}
\end{table}

\begin{table}[t]
  \centering
  \small
  \begin{tabular}{@{}p{5.6cm}rrr@{}}
  \toprule
  Comparison outcome & TX & GA & NY \\
  \midrule
  Both find an age gate                                        & 14 & 12 & 0 \\
  We find an age gate, they find no provider                   & 47 & 45 & 0 \\
  They find a provider, we find an account wall                & 4  & 4  & 1 \\
  They find a provider, we find a geo-block                    & 1  & 1  & 0 \\
  They find a provider, we find a self-attestation gate           & 0  & 1  & 1 \\
  They find a provider, we find the page open                  & 6  & 9  & 7 \\
  \bottomrule
  \end{tabular}
  \caption{Agreement between our compliance labels and the provider detection of Minocha et al.~\cite{minocha2026papers}, on the sites shared with their crawl. Our labels come from our classifier; we hand-verify each disagreement through a proxy. Their method finds 23\% of the age gates we identify in Texas and 21\% in Georgia; New York has no age-verification law and serves as a control.}
  \label{tab:pp}
\end{table}

\section{Browsing Data Summary}
A descriptive summary of the devices in the Comscore mobile panel (described in \S\ref{sec:data-summary}) is shown in Tables~\ref{tab:descriptives} and \ref{tab:intensity}.
\begin{table*}[t]
  \centering
  \small
  \begin{tabular}{lrrrrrr}
  \toprule
  & & \multicolumn{2}{c}{Study 1} & \multicolumn{3}{c}{Study 2} \\
  \cmidrule(lr){3-4} \cmidrule(lr){5-7}
  Variable & Full panel & Treated & Control & Age verif. & Geo-block & Matched ctrls. \\
  \midrule
  \multicolumn{7}{l}{\textbf{Demographics}} \\
  \quad Age (mean) & 41.8 & 40.8 & 40.9 & 39.0 & 39.3 & 41.1 \\
  \quad Age (s.d.) & 14.7 & 13.6 & 14.3 & 13.1 & 11.8 & 14.1 \\
  \quad Female (\%) & 52.6 & 48.4 & 46.5 & 41.0 & 36.8 & 48.1 \\
  \quad Male (\%) & 47.4 & 51.6 & 53.5 & 59.0 & 63.2 & 51.9 \\
  \quad Children present (\%) & 42.0 & 46.3 & 43.1 & 48.6 & 42.9 & 44.2 \\
  \addlinespace
  \multicolumn{7}{l}{\textbf{Platform (\%)}} \\
  \quad Android & 82.3 & 83.2 & 82.3 & 87.8 & 99.4 & 89.0 \\
  \quad iOS & 17.7 & 16.8 & 17.7 & 12.2 & 0.6 & 11.0 \\
  \addlinespace
  \multicolumn{7}{l}{\textbf{Household income (\%)}} \\
  \quad Less than 25,000 & 34.1 & 31.7 & 32.4 & 24.8 & 35.0 & 26.5 \\
  \quad 25,000 - 39,999 & 16.4 & 19.5 & 16.1 & 21.4 & 13.5 & 16.5 \\
  \quad 40,000 - 59,999 & 17.2 & 19.2 & 17.0 & 20.6 & 16.6 & 19.9 \\
  \quad 60,000 - 74,999 & 6.1 & 6.4 & 6.4 & 5.8 & 6.7 & 7.1 \\
  \quad 75,000 - 99,999 & 13.9 & 12.3 & 14.7 & 13.4 & 13.5 & 13.3 \\
  \quad 100,000 or more & 12.3 & 11.0 & 13.5 & 14.0 & 14.7 & 16.7 \\
  \addlinespace
  \multicolumn{7}{l}{\textbf{Household size (\%)}} \\
  \quad 1 & 22.1 & 18.4 & 22.1 & 18.2 & 17.8 & 19.3 \\
  \quad 2 & 26.2 & 25.7 & 25.3 & 24.6 & 30.1 & 25.7 \\
  \quad 3 & 17.7 & 20.5 & 17.7 & 20.2 & 14.7 & 17.5 \\
  \quad 4 & 14.6 & 15.6 & 15.0 & 16.8 & 17.2 & 16.8 \\
  \quad 5+ & 19.4 & 19.9 & 19.8 & 20.2 & 20.2 & 20.7 \\
  \addlinespace
  \multicolumn{7}{l}{\textbf{Weekly activity}} \\
  \quad Total browsing (min/wk) & 1,021 & 1,313 & 1,184 & 1,494 & 1,627 & 1,493 \\
  \quad Adult browsing (min/wk) & 11 & 18 & 17 & 28 & 40 & 23 \\
  \quad Adult share of total (\%) & 2.0 & 2.8 & 2.8 & 2.2 & 3.3 & 1.7 \\
  \quad VPN ever used (\%) & 8.9 & 13.6 & 12.2 & 14.8 & 19.0 & 12.0 \\
  \addlinespace
  \multicolumn{7}{l}{\textbf{Panel coverage}} \\
  \quad Tenure (weeks) & 17.0 & 64.0 & 36.0 & 60.0 & 67.0 & 63.0 \\
  \addlinespace
  \multicolumn{7}{l}{\textbf{Sample size}} \\
  \quad Devices & 107,444 & 4,696 & 28,721 & 500 & 163 & 3,658 \\
  \bottomrule
  \end{tabular}
  \begin{minipage}{0.78\textwidth}\vspace{2pt}
  \footnotesize \textit{Notes:} ``Tenure'' refers to the longest consecutive period that we observe any weekly activity for a given device.
  \end{minipage}
  \caption{Summary statistics for all devices across studies, treatments, and arms.}
  \label{tab:descriptives}
\end{table*}

\begin{table*}[tb]
  \centering
  \small
  \begin{tabular}{lrrrrrr}
  \toprule
  Group & Devices & \% of devices & Adult C. min/wk & \% of total Adult C. & Weeks w/ Adult C. (\%) & Total min/wk \\
  \midrule
  No Adult Browsing & 31,987 & 29.8 & 0.00 & 0.0 & 0.0 & 780 \\
  Light & 25,158 & 23.4 & 0.36 & 1.0 & 11.2 & 1,061 \\
  Moderate & 25,146 & 23.4 & 4.49 & 10.1 & 43.3 & 1,096 \\
  Heavy & 25,153 & 23.4 & 43.22 & 89.0 & 80.7 & 1,212 \\
  \bottomrule
  \end{tabular}
  \begin{minipage}{\columnwidth}\vspace{2pt}
  \end{minipage}
    \caption{Adult content consumption by intensity. Light, moderate, and heavy are terciles among those with any adult consumption.}
    \label{tab:intensity}
\end{table*}

\section{Robustness Test Methodology and Results}
\label{apx:robustness}

We conduct five sets of robustness checks. First, we check whether covariates are balanced across groups and study arms. Second, we estimate the effect of AV laws on non-adult content consumption as a placebo test. Third, we check whether the choice of reference period affects our results. Fourth, we test whether individual states drive our results. Lastly, we test whether our results depend on how we define website compliance.

\subsection{Covariate Balance}
\label{apx:covariate_balance}

\begin{figure}[htbp]
    \centering
    \begin{subfigure}[b]{\linewidth}
        \centering
        \caption{Study 1}
        \includegraphics[width=\linewidth, trim=0 0 0 9, clip]{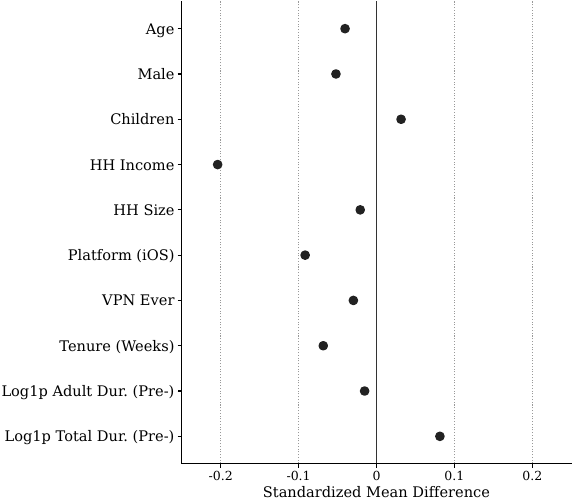}
        \label{fig:s1-love}
    \end{subfigure}
    \\
    \begin{subfigure}[b]{\linewidth}
        \centering
        \caption{Study 2}
        \includegraphics[width=\linewidth]{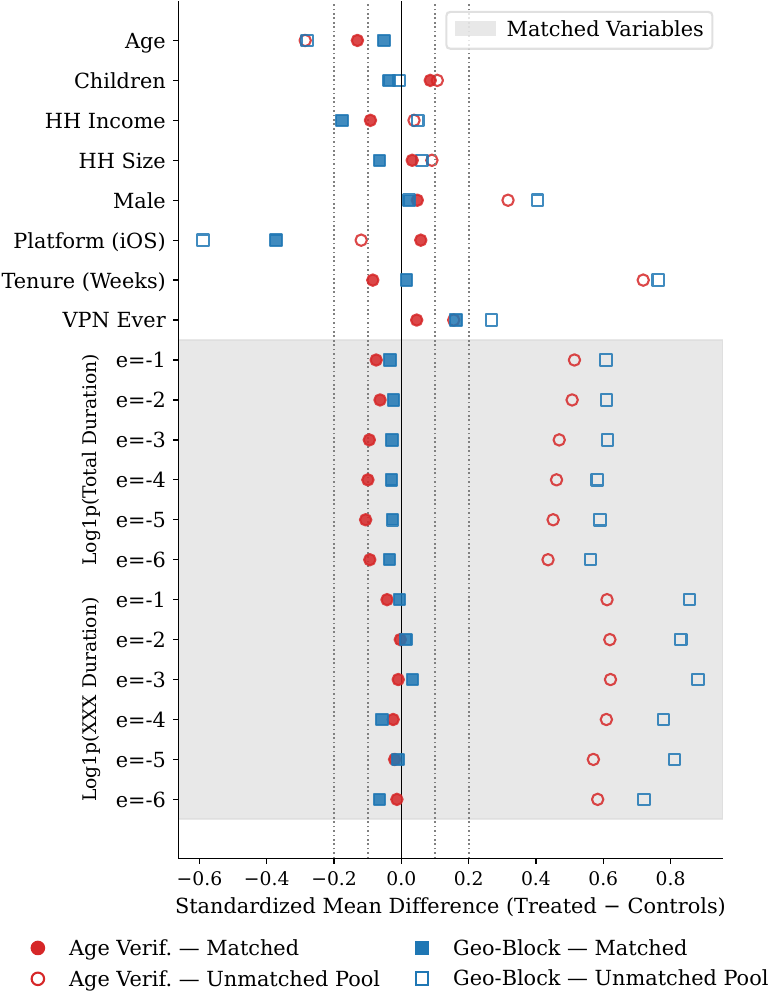}
        \label{fig:s2_love_plot}
    \end{subfigure}
    \caption{Covariate balance showing standardized mean differences between treatment and control units for Study 1 (a) and Study 2 (b). The latter shows matched and unmatched differences.}
    \label{fig:love-combined}
\end{figure}

We check that treated and control units are comparable absent treatment by observing whether covariates are balanced across groups. Systematic differences in pre-period consumption, demographics, or device composition would leave the results vulnerable to confounding differences attributable to who was exposed to a compliance mechanism rather than to the mechanism itself. We therefore report standardized mean differences across covariates for both studies before turning to the event-study estimates in Figures~\ref{fig:s1-love} and ~\ref{fig:s2_love_plot}.

Study~1 and Study~2 require different balance diagnostics because they rest on different identification strategies. Study 1's stacked design draws controls without matching, so its balance check is a comparability diagnostic: are treated and control units in each stack similar on observable characteristics? Study 2 matches each encounter as described in \S\ref{subsec:matching} because devices that encounter age gates are typically heavier adult content consumers. In this case, the covariate balance check is: how much did matching close gaps that exist in the unmatched candidate pool?

For Study 1, we compute standardized mean differences (SMDs) within each of the 24 state stacks and summarize the distribution across stacks (mean, min, max) for pre-period log1p adult and non-adult consumption, VPN activity, panel tenure, and five demographic covariates (age, gender, presence of children, household income, household size). Every covariate stays within conventional bounds: the largest mean SMD is 0.196, on household income. The covariate balance is shown in Figure~\ref{fig:s1-love}. For Study 2, we evaluate SMDs separately for the age-gate and geo-block arms. Figure~\ref{fig:s2_love_plot} shows both matched and unmatched pools. Both arms balance cleanly after matching, except for the proportion of iOS devices in the geo-block arm, indicating that the geo-block category has a higher proportion of Android devices than the control group. We do not expect this imbalance to meaningfully impact the estimates.

\subsection{Estimating Non-Adult Consumption}
\label{apx:placebo}

\begin{figure}
    \centering
    \includegraphics[width=\linewidth]{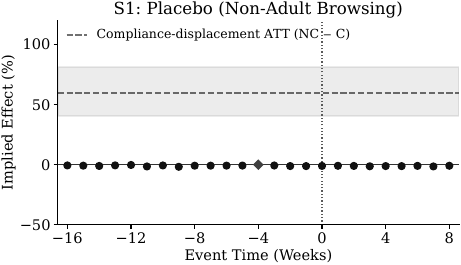}
    \caption{Placebo results on non-adult content consumption relative to the main compliance interaction model in Figure~\ref{fig:s1-compliance-interaction}.}
    \label{fig:placebo}
\end{figure}

As a placebo check, we also estimate the effect of AV laws on non-adult content consumption, an outcome the law is not designed to affect. Since state AV laws target adult content specifically, any detected effect on non-adult consumption would suggest our estimates reflect panel attrition, a coincident shock, or confounding at the state-week level rather than the AV mechanism itself. A null result or small effect here is evidence that the compliance-displacement pattern we identify in adult content consumption is specific to the treatment channel rather than an artifact of the estimator or the panel.

The event study plot is shown in Figure~\ref{fig:placebo}. The placebo effect is statistically indistinguishable from zero and small in magnitude ($-0.70\%$, $p=0.177$), compared to the $55.91\%$ compliance-displacement effect we identify in adult consumption. The non-adult browsing series is estimated more precisely than our main outcome (placebo SE is $0.157\times$ the main-effect SE), so this result does not undermine the interpretation of our main findings.

\begin{table}[tb]
  \centering
  \begin{minipage}{\columnwidth}\centering
  \resizebox{0.99\columnwidth}{!}{%
  \small
  \begin{tabular}{lrrrr}
  \toprule
   & \multicolumn{4}{c}{Reference period ($e$)} \\
  \cmidrule(lr){2-5}
   & $-12$ & $-8$ & $-4$ (main) & $-1$ \\
  \midrule
  Total Adult Act. & 0.009 & -0.033 & -0.013 & -0.039$^{**}$ \\
  \quad SE & (0.026) & (0.037) & (0.033) & (0.019) \\
  \quad IE (\%) & 0.9 & -3.3 & -1.3 & -3.8 \\
  \addlinespace
  Compliant & -0.322$^{***}$ & -0.364$^{***}$ & -0.313$^{***}$ & -0.310$^{***}$ \\
  \quad SE & (0.053) & (0.058) & (0.039) & (0.038) \\
  \quad IE (\%) & -27.6 & -30.5 & -26.8 & -26.6 \\
  \addlinespace
  Non-comp. & 0.177$^{***}$ & 0.126$^{***}$ & 0.132$^{***}$ & 0.091$^{***}$ \\
  \quad SE & (0.036) & (0.042) & (0.050) & (0.035) \\
  \quad IE (\%) & 19.3 & 13.4 & 14.1 & 9.6 \\
  \addlinespace
  NC $-$ C & 0.499$^{***}$ & 0.489$^{***}$ & 0.444$^{***}$ & 0.401$^{***}$ \\
  \quad SE & (0.072) & (0.059) & (0.062) & (0.060) \\
  \quad IE (\%) & 64.7 & 63.1 & 55.9 & 49.3 \\
  \bottomrule
  \end{tabular}%
  }\\[6pt]
  \end{minipage}
  \begin{minipage}{\columnwidth}\vspace{2pt}
  \footnotesize
  \textit{Notes:} IE denotes the implied percentage effect,
  $100(e^{\beta}-1)$. The primary specification uses $e=-4$ as
  the reference period.
  $^{*}p<0.10$, $^{**}p<0.05$, $^{***}p<0.01$.
  \end{minipage}
  \caption{Sensitivity of the law-enforcement estimates to the event-time
  reference period for Study~1's specification in
  Table~\ref{tab:main-results}.}
  \label{tab:s1_refperiod_robustness}
\end{table}

\begin{table}[tb]
  \centering
  \begin{minipage}{\columnwidth}\centering
  \resizebox{0.85\columnwidth}{!}{%
  \small
  \begin{tabular}{lrrr}
  \toprule
   & \multicolumn{3}{c}{Reference period ($e$)} \\
  \cmidrule(lr){2-4}
   & $-6$ & $-4$ & $-1$ (main)  \\
  \midrule
  \multicolumn{4}{l}{\textit{Total Adult Activity}} \\
  Age verification & 0.090 & 0.060 & 0.092 \\
  \quad SE & (0.061) & (0.052) & (0.056) \\
  \quad IE (\%) & 9.4 & 6.2 & 9.6 \\
  \addlinespace
  Geo-block & 0.099 & 0.151$^{**}$ & 0.129 \\
  \quad SE & (0.074) & (0.072) & (0.087) \\
  \quad IE (\%) & 10.4 & 16.3 & 13.7 \\
  \addlinespace
  Gap (Geo $-$ Age) & 0.009 & 0.090 & 0.037 \\
  \quad SE & (0.096) & (0.088) & (0.104) \\
  \quad IE (\%) & 0.9 & 9.5 & 3.8 \\
  \addlinespace
\multicolumn{4}{l}{\textit{Comp. Interaction}} \\
Geo $-$ Age (NC$-$C) & 0.723$^{***}$ & 0.706$^{***}$ & 0.637$^{***}$ \\
\quad SE & (0.222) & (0.214) & (0.205) \\
\quad IE (\%) & 106.0 & 102.6 & 89.2 \\
  \bottomrule
  \end{tabular}%
  }\\[6pt]
  \end{minipage}
  \begin{minipage}{\columnwidth}\vspace{2pt}
  \footnotesize $^{*}p<0.10$, $^{**}p<0.05$, $^{***}p<0.01$.
  \end{minipage}
\caption{Sensitivity of the gate-encounter estimates, for each arm, to the event-time reference period for Study~2's specification in Table~\ref{tab:main-results}}
  \label{tab:s2_refperiod_robustness}
\end{table}

\subsection{Estimates With Other Reference Periods}
\label{apx:reference-periods}

The choice of pre-period reference week in an event-study specification is a parameter choice that can impact results. If anticipatory behavior is already underway prior to the treatment (e.g., the week prior), normalizing to that week absorbs part of the true effect into the baseline and biases every subsequent coefficient toward zero. On the other hand, selecting an outlier week with lower estimates could inflate the subsequent estimates.

As a check on sensitivity to the choice of pre-period reference week, we re-estimate the primary Study 1 and Study 2 specifications across a grid of reference periods, holding all other specification choices (window, sample, fixed effects, clustering) fixed at their primary-specification values. For Study 1 we sweep $e \in \{-12, -8, -4, -1\}$; for Study 2, $e \in \{-6, -4, -1\}$. Table~\ref{tab:s1_refperiod_robustness} and Table~\ref{tab:s2_refperiod_robustness} report the results.

In Study 1, the compliance-displacement contrast is significant at $p<0.01$ across every reference period, with the non-compliant-minus-compliant difference ranging from 0.401 to 0.499 log points (compliant ATT: $-0.310$ to $-0.364$, all $p<0.01$; non-compliant ATT: $0.091$ to $0.177$, all $p<0.01$). The magnitude declines monotonically as the reference period approaches the law date ($e=-12 \to e=-1$), indicating possible anticipatory behavior leading into enactment. The same pattern affects total adult consumption, which is statistically indistinguishable from zero at every reference period except $e=-1$ ($-0.039$, $p<0.05$; Table~\ref{tab:s1_refperiod_robustness}), where the slightly elevated baseline week makes the post-period change appear more negative.

In Study 2, the arm-contrast on the compliance-displacement difference (Geo $-$ Age) is stable and significant at $p<0.01$ across all three grid points ($0.723$ at $e=-6$; $0.706$ at $e=-4$; $0.637$ at $e=-1$), driven throughout by a geo-block non-compliant-minus-compliant difference that is significant at every reference period ($0.534$ to $0.653$) against an age-gate difference that remains small and statistically indistinguishable from zero throughout ($-0.114$ to $-0.053$).

\begin{figure}[hb!]
    \centering
    \includegraphics[width=\linewidth]{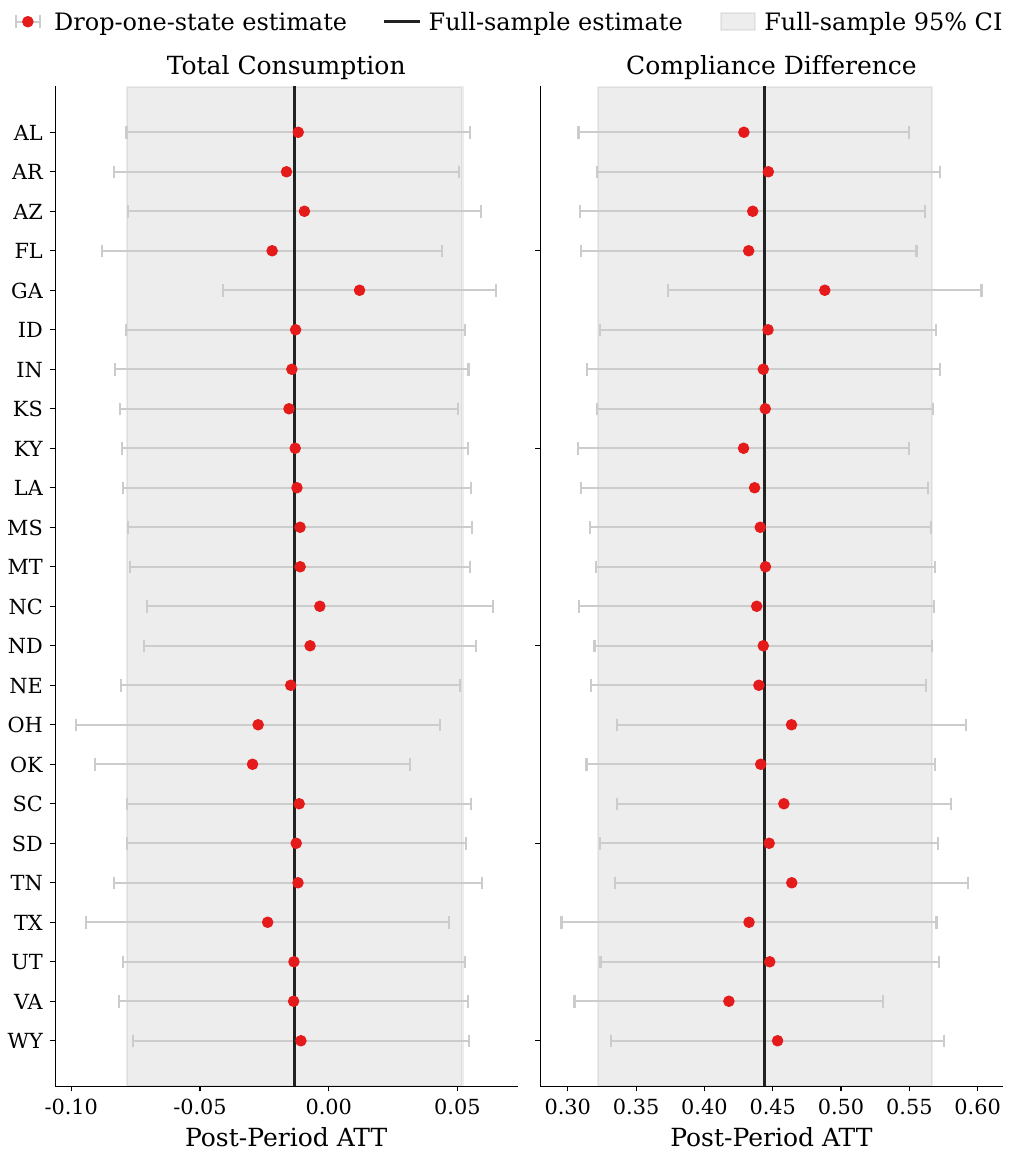}
    \caption{Leave-one-out robustness tests for Study~1 estimates: total adult consumption (left) and compliance difference (right).}
    \label{fig:s1_loo}
\end{figure}

\subsection{Leave-one-out Robustness Test}
\label{apx:loo-tests}
A concern in study designs that pool treatment effects across heterogeneous units is that the pooled estimate may be driven disproportionately by a small subset of large or idiosyncratic contributors rather than reflecting a broadly shared response to treatment. Our study shares this concern. A leave-one-out (LOO) analysis addresses this directly by testing whether the sign, magnitude, and significance of our key estimates survive the removal of any single contributing unit.

We implement a LOO test for each design. For Study 1, we remove each state's law-date stack in turn. For Study 2, we remove treated encounter stacks according to the treated device's home state while retaining their matched controls, then refit both the total-consumption and compliance models. In both cases we iteratively recompute the estimand of interest---the compliance-displacement gap in Study 1 and the geo-block/age-gate arm contrast in Study 2---under each exclusion and report the resulting distribution of point estimates. This approach identifies whether any specific state is exerting outsized leverage.

\paragraph{Results.} In Study 1, excluding each of the 24 treated states in turn left both key estimates stable in magnitude and statistical interpretation. The pooled post-period effect on total adult content consumption (baseline: $-0.013$, $p=0.691$) ranged from $-0.030$ to $+0.012$ across exclusions and remained statistically indistinguishable from zero in every case (all $p\geq0.342$). The compliance-displacement gap (baseline: $+0.444$, $p<0.001$) remained positive and statistically significant in every exclusion, ranging from $+0.418$ to $+0.488$ (all $p<0.001$). Georgia exerted the greatest leverage on the total-consumption estimate; excluding it moved that estimate to $+0.012$ and the compliance-displacement gap to $+0.488$. No single exclusion changed either conclusion.

In Study 2, we distinguish the main-outcome arm contrast, which was not statistically significant in the full sample (baseline gap: $+0.037$, $p=0.723$), from the compliance-displacement arm contrast, which is the design's central estimand (baseline: age-gate $-0.104$, $p=0.438$; geo-block $+0.534$, $p<0.001$; gap $+0.637$, $p=0.002$). As expected for a null estimate, the main-outcome gap fluctuated in sign under exclusion, ranging from $-0.031$ to $+0.123$. The compliance-displacement gap, by contrast, remained large and stable across all 24 state exclusions, ranging from $+0.542$ to $+0.773$. Its largest absolute change from the full-sample estimate was $0.135$. Excluding North Carolina produced the largest increase in the gap, to $+0.773$, while excluding Georgia produced the largest reduction, to $+0.542$. These exclusions left the conclusion unchanged: greater compliance displacement under geo-blocking than under age-gating.

\begin{figure*}
    \centering
    \begin{subfigure}{0.8\linewidth}
        \centering
        \caption{Total Adult consumption.}
        \includegraphics[width=\linewidth]{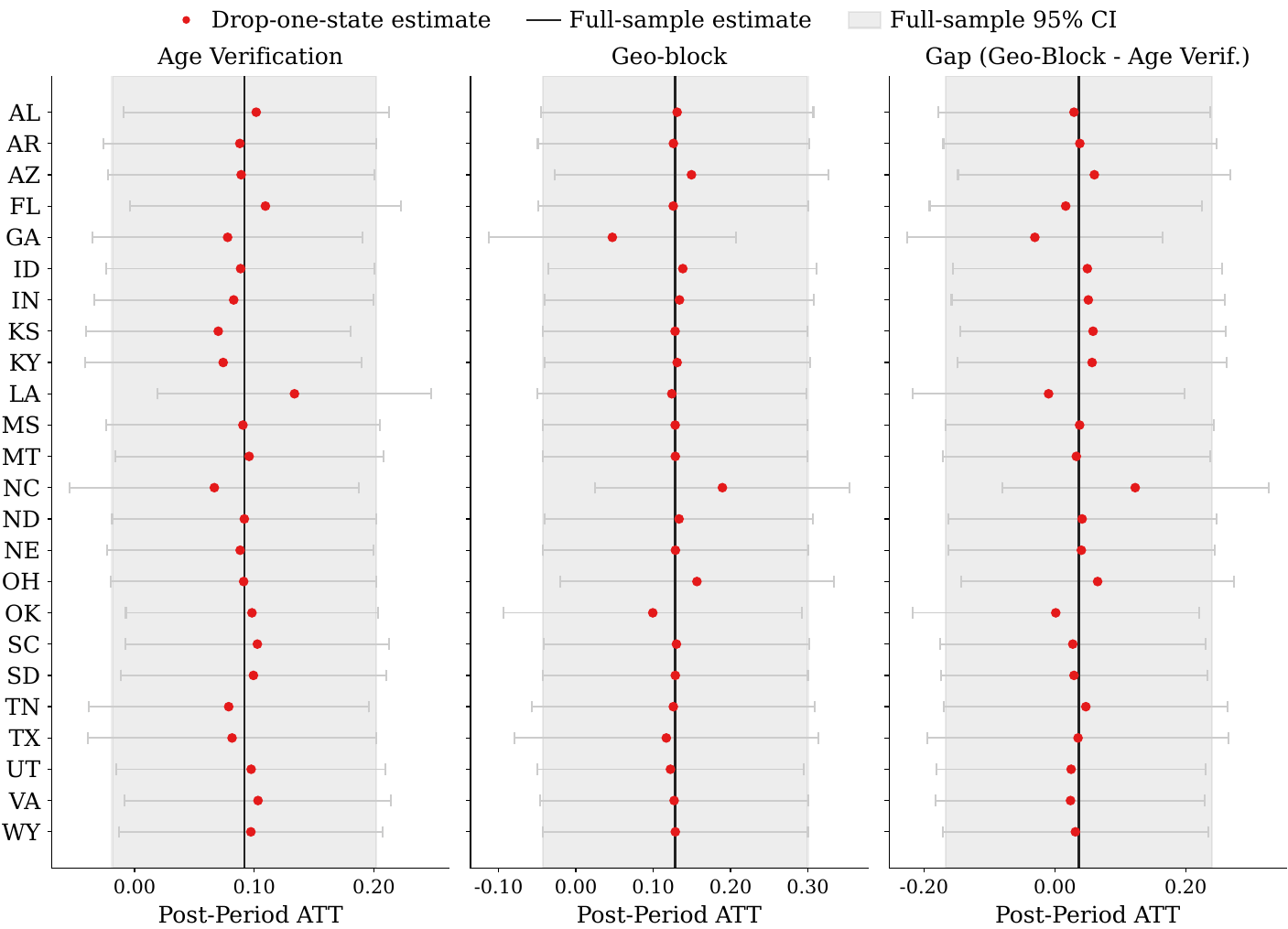}
        \label{fig:s2_loo_main}
    \end{subfigure}
    \\
    \begin{subfigure}{0.8\linewidth}
        \centering
        \caption{Compliance difference.}
        \includegraphics[width=\linewidth]{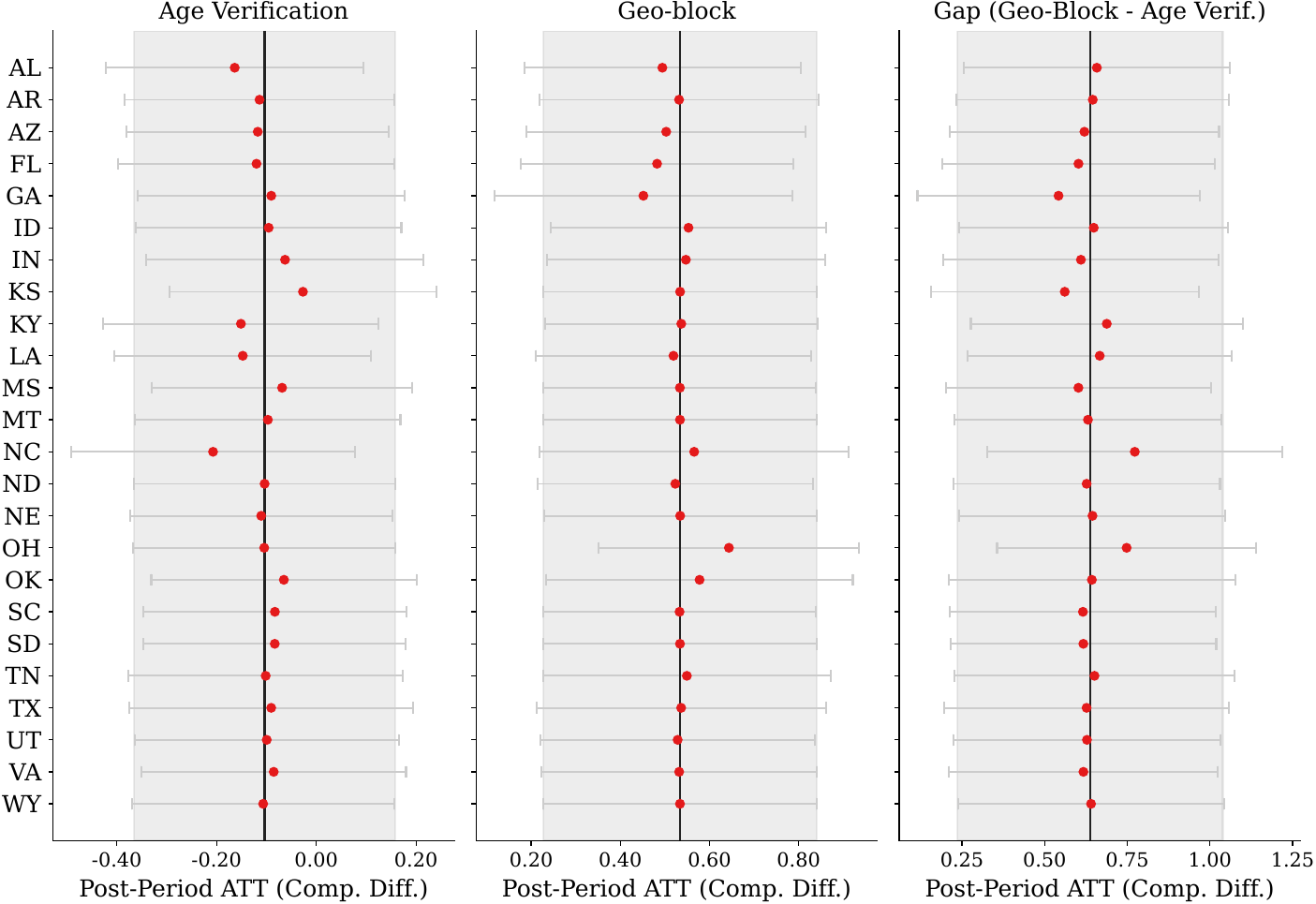}
        \label{fig:s2_loo_compliance_diff}
    \end{subfigure}
    \caption{Leave-one-out robustness tests for Study~2 estimates across arms.}
    \label{fig:loo_combined}
\end{figure*}

\subsection{Alternative Compliance Definitions}
\label{apx:compliance-definitions}

Our primary analysis labels a website compliant if it presents a compliance mechanism in all but at most two of the AV-law states where we could determine its outcome, and it counts account walls as compliant. Both choices may overstate compliance: a website that restricts access in most but not all law states still leaves an open path elsewhere, and we cannot verify that age assurance follows account creation (\S\ref{sec:limitations}). We therefore re-estimate the Study~1 and Study~2 compliance specifications under three stricter definitions: (i) account walls count as noncompliant; (ii) a website must comply in every AV-law state where we could determine its outcome; and (iii) both. We hold all other specification choices fixed, and uncategorized websites remain uncategorized, so total adult consumption is unchanged by construction; only its split between compliant and noncompliant websites changes. In every definition we treat the seven Aylo domains (e.g., pornhub.com) and the two xHamster domains as compliant, because we manually verified their compliance and because they receive a large share of adult traffic. The three definitions reclassify 137, 33, and 175 websites as noncompliant, reducing the number of compliant websites from 242 to 105, 209, and 67, and the share of categorized adult browsing time on compliant websites from 41.3\% to 37.1\%, 38.8\%, and 34.3\%, respectively.

Our displacement findings hold under every definition. In Study~1, the noncompliant-minus-compliant difference increases from 0.444 to 0.519, 0.468, and 0.546 (all $p<0.01$). The increase comes from a larger decline on the remaining compliant websites (compliant ATT between $-0.337$ and $-0.414$), while the noncompliant ATT barely moves ($0.131$ to $0.136$). This matches our expectation that counting account walls as compliant biases the estimated displacement downward. In Study~2, the geo-block difference attenuates from 0.534 to between 0.386 and 0.483 but remains significant (all $p<0.05$), while the age-gate difference remains small and insignificant ($-0.125$ to $-0.175$, all $p>0.10$). The difference between arms (Geo $-$ Age) therefore persists, ranging from 0.561 to 0.608 (all $p<0.05$), compared with 0.637 in the primary specification. Its compliant component remains significant ($-0.368$ to $-0.418$, all $p<0.05$), whereas its noncompliant component is marginally significant without account walls ($p=0.091$) and not significant when compliance is required in every state ($p=0.132$ and $0.191$).

\end{document}